\documentclass[11pt]{article}
\usepackage[letterpaper,margin=1in]{geometry}
\usepackage[T1]{fontenc}
\usepackage{textcomp}
\usepackage{mathpazo}
\usepackage{microtype}
\usepackage{amsmath,amssymb,booktabs,longtable,array,calc,iftex,xcolor,graphicx,flafter}
\usepackage{amsthm}
\theoremstyle{plain}
\newtheorem{theorem}{Theorem}
\newtheorem{lemma}[theorem]{Lemma}
\newtheorem{proposition}[theorem]{Proposition}
\newtheorem{corollary}[theorem]{Corollary}
\usepackage[round,authoryear]{natbib}
\usepackage[hidelinks]{hyperref}
\newcommand{\PaperTitleMain}{Fixed versus adaptive verification of max--min fuzzy queries\\from pairwise projections}
\newcommand{\PaperTitlePDF}{Fixed versus adaptive verification of max\textendash min fuzzy queries from pairwise projections}
\newcommand{\PaperKeywords}{Fuzzy relations, Max\textendash min queries, Query complexity, Adaptive verification, Knowledge graphs}
\def\ArtifactRepoURL{https://github.com/rachael1216/adaptive-fuzzy-verification/tree/v1.0.0}
\def\ArtifactRepoDisplay{github.com/rachael1216/adaptive-fuzzy-verification}

\newcommand{\PaperAuthorNames}{Ruiqi Liu, Yanlan Kang, and William Cheng-Chung Chu}
\newcommand{\PaperByline}{%
  Ruiqi Liu\textsuperscript{1,2,3},\enspace
  Yanlan Kang\textsuperscript{1,2,*},\enspace
  William Cheng-Chung Chu\textsuperscript{1,*}}
\newcommand{\PaperFuyaoName}{School of Computing and Artificial Intelligence,
  Fuyao University of Science and Technology}
\newcommand{\PaperFuyaoAddress}{104 Zhihui Avenue, Minhou County, Fuzhou, Fujian 350109, China}
\newcommand{\PaperIMPFName}{Institute for Medical Philosophy and Future
  Artificial Intelligence}
\newcommand{\PaperIMPFAddress}{Rare Earth High-Tech Industrial Development
  Zone, Baotou 014010, Inner Mongolia, China}
\newcommand{\PaperFudanName}{Research Institute of Intelligent Complex Systems, Fudan University}
\newcommand{\PaperFudanAddress}{220 Handan Road, Shanghai 200433, China}
\newcommand{\PaperKangEmail}{\href{mailto:21110860035@m.fudan.edu.cn}{21110860035@m.fudan.edu.cn}}
\newcommand{\PaperChuEmail}{\href{mailto:20240831@fyust.edu.cn}{20240831@fyust.edu.cn}}

\hypersetup{pdftitle={\PaperTitlePDF},pdfauthor={\PaperAuthorNames},pdfkeywords={\PaperKeywords}}

\definecolor{proofbg}{RGB}{246,248,251}
\definecolor{proofborder}{RGB}{206,216,228}
\definecolor{proofaccent}{RGB}{52,84,122}
\newsavebox{\proofboxcontent}
\renewenvironment{proof}[1][\proofname]{%
  \par\medskip\noindent
  \begin{lrbox}{\proofboxcontent}%
  \begin{minipage}{\dimexpr\linewidth-23.5pt\relax}%
  \setlength{\parskip}{0.35em}%
  \pushQED{\qed}%
  {\itshape #1.}\enspace\ignorespaces
}{%
  \popQED
  \end{minipage}%
  \end{lrbox}%
  \begingroup
  \fboxsep=7pt\fboxrule=0.5pt%
  \fcolorbox{proofborder}{proofbg}{%
    \textcolor{proofaccent}{\vrule width 2.5pt}\hspace{6pt}%
    \usebox{\proofboxcontent}%
  }%
  \endgroup
  \par\medskip
}

\newcounter{algorithm}
\newcommand{\F}{\mathcal F}
\newcommand{\G}{\mathcal G}
\newcommand{\crit}{T}

\newcommand{\Cert}{C}
\newcommand{\supp}{\operatorname{supp}}
\newcommand{\half}{\tfrac12}
\newcommand{\wdname}{WD50K (100)}
\newcommand{\eps}{\varepsilon}
\newcommand{\minihead}[1]{\paragraph{#1}}
\newcommand{\appref}[1]{Appendix~\ref{#1}}

\AddToHook{cmd/appendix/after}{%
  \counterwithin{table}{section}%
  \counterwithin{figure}{section}%
  \counterwithin{equation}{section}%
}

\let\PaperArticleParagraph\paragraph
\renewcommand{\paragraph}[1]{\PaperArticleParagraph{#1.}}
\title{%
  \begin{minipage}[t]{\textwidth}
    \centering
    \hrule height .85pt
    \vspace{9pt}
    \raisebox{-.5\height}{\includegraphics[height=24pt,trim=19bp 19bp 16bp 16bp,clip]{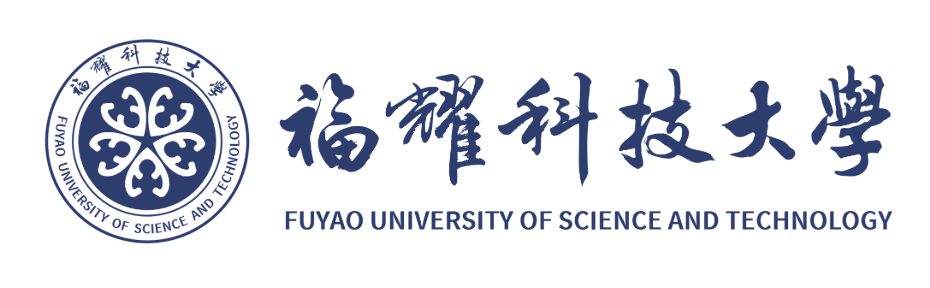}}%
    \hspace{14pt}%
    \raisebox{-.5\height}{\includegraphics[height=19pt]{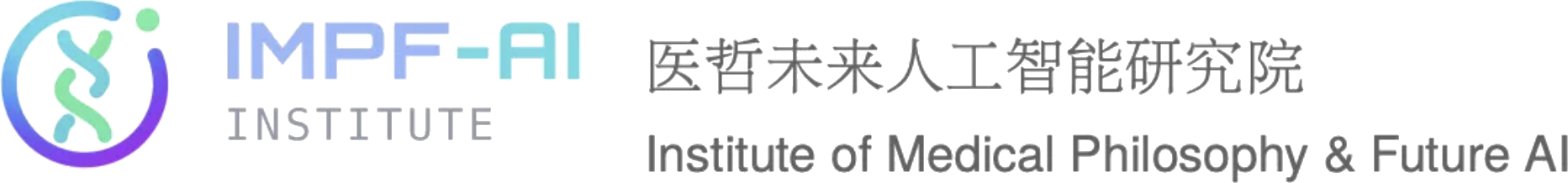}}%
    \hspace{14pt}%
    \raisebox{-.5\height}{\includegraphics[height=26pt]{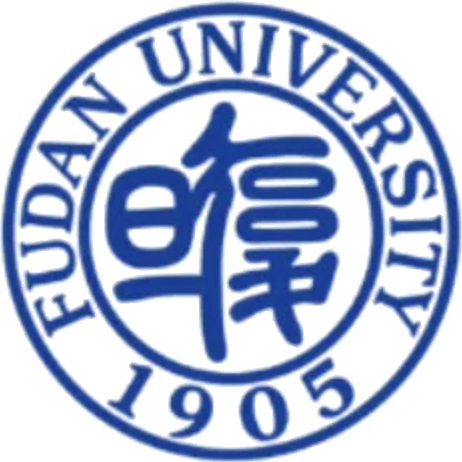}}\par
    \vspace{9pt}
    {\LARGE\bfseries \PaperTitleMain\par}
    \vspace{9pt}
    \hrule height .35pt
  \end{minipage}%
}
\newcommand{\PaperArxivAuthorBlock}{%
  \parbox{\dimexpr\textwidth-2\tabcolsep\relax}{%
    \centering
    {\normalsize\bfseries \PaperByline\par}
    \vspace{.65em}
    {\footnotesize
      \textsuperscript{1}\,\PaperFuyaoName\par
      \PaperFuyaoAddress\par
      \vspace{.2em}
      \textsuperscript{2}\,\PaperIMPFName\par
      \PaperIMPFAddress\par
      \vspace{.2em}
      \textsuperscript{3}\,\PaperFudanName\par
      \PaperFudanAddress\par
      \vspace{.4em}
      \textsuperscript{*}\,Corresponding authors (please direct correspondence to Yanlan Kang)\par
      Yanlan Kang (\PaperKangEmail)\quad William Cheng-Chung Chu (\PaperChuEmail)\par
      \vspace{.35em}
      \href{\ArtifactRepoURL}{%
        \raisebox{-0.17ex}{\includegraphics[height=1.45ex]{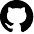}}%
        \hspace{0.35em}\texttt{\ArtifactRepoDisplay}}\par
    }
  }%
}
\author{\PaperArxivAuthorBlock}
\date{}

\begin{document}
\maketitle
\vspace{-1.4em}
\begin{abstract}
Hyper-relational knowledge bases and ternary fuzzy relations are commonly summarized by pairwise maximum projections, which preserve every two-attribute marginal while discarding joint tuple incidence. Evaluating max--min fuzzy queries within an absolute tolerance $\eps$ from projected views alone therefore leaves many scores indeterminate and forces costly tuple inspection. Existing theories of max--min fuzzy relation equations, view determinacy, and independent-interval explorable uncertainty omit the cross-fiber coupling induced by shared projections, where a negative probe on one fiber can compel a witness settling a disjoint query. Combining max--min witness characterization with decision-tree complexity, certificate complexity, and combinatorial packing, we establish exact worst-case verification costs for fixed and adaptive policies. For any single query or batch of point queries, a unique nonadaptive order attains the minimax error at every budget, so adaptivity yields no worst-case reduction. For local query batches under exact binary projections (adaptive depth $\le d$, $\le h$ queries per fiber), a sharp dichotomy holds on any finite scale containing zero and a grade above $2\eps$: the largest minimum fixed cost is $\Theta(d^2)$ when $2\eps$-proximity is transitive, and $\Theta(d^2\min\{h,d\})$ otherwise. Computing optimal adaptive depth is NP-hard even for disjoint single-orientation queries, an exact recursion governs the graph-coupled case, and two-row families admit four-reply certificates despite unbounded search depth. Empirically, online focal-row updates with cross-row singleton propagation cut tuple reads by 19.13\% on WD50K (100) and 14.52\% on JF17K versus cached scans (serial break-even latencies 3.7--12.7~\textmu s/read), while graded star ratings on MovieLens 100K lower fixed budgets by 24.55\%--48.22\%. These results advance fuzzy relation equation theory to interactive query verification and extend explorable uncertainty to coupled projections; moreover, the single-query bounds generalize to continuous monotone coordinate maps (including max--product), the separation exponents persist under randomized policies, and the framework spans binary, graded, exact, and interval projections.
\end{abstract}


\section{Introduction}
\begin{figure}[t]
\centering
\includegraphics[width=\linewidth]{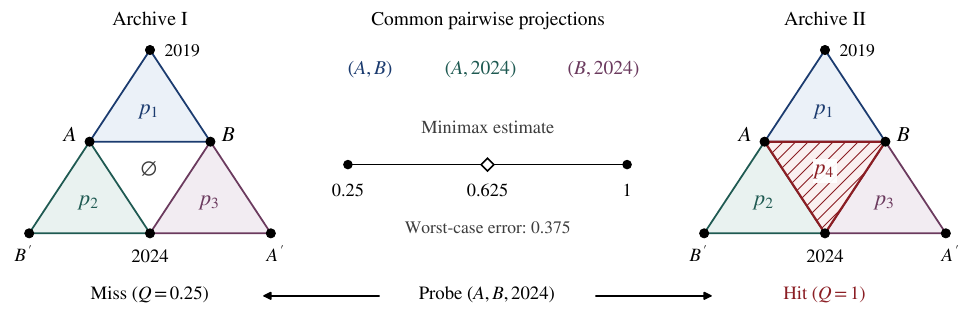}
\caption{Two ternary archives with identical pairwise projections. Both contain the three outer triples $p_1,p_2,p_3$, colored to match the pairwise maxima $(A,B)$, $(A,2024)$, and $(B,2024)$ that they witness. Inserting the hatched triple $p_4=(A,B,2024)$ raises the max--min score $Q$ from $0.25$ to $1$ without altering any pairwise projection. Primes distinguish authors.}
\label{fig:pairs}
\end{figure}

Suppose an auditor queries a bibliographic index that stores only pairwise co-occurrence summaries: authors $A$ and $B$ have collaborated, $A$ published in 2024, and $B$ published in 2024. Determining the year of their most recent joint publication reduces to checking whether those three pairwise entries come from a single paper. As illustrated in Figure~\ref{fig:pairs}, three separate papers already witness all three pairs, so inserting the target triple $(A,B,2024)$ leaves every pairwise projection unchanged. Assigning recency grade $0.25$ to 2019 and $1$ to 2024 yields attainable scores of $0.25$ and $1$, a minimax estimate of $0.625$, and worst-case error $0.375$. One tuple probe at $(A,B,2024)$ settles the query: a hit confirms 2024, whereas a miss leaves 2019 as the sole compatible date.

This scenario exemplifies a pervasive problem in knowledge-based systems and hyper-relational knowledge graphs, where ternary fuzzy relations are summarized by pairwise maximum projections~\citep{Zadeh1971,Noy2006}. Although pairwise projections preserve every two-attribute marginal maximum, they discard joint incidence among triples, leaving max--min query scores bounded yet frequently indeterminate. We investigate how many tuple inspections are needed to verify a batch of queries within an absolute tolerance $\eps$, and identify the exact structural conditions under which adaptive probing reduces worst-case cost over any fixed plan.

\paragraph{Motivation and theoretical gap}
Three established frameworks address adjacent questions without resolving interactive verification cost: max--min fuzzy relation equations characterize extremal solutions~\citep{Sanchez1976,DiNola1989} rather than probing complexity; view determinacy tests whether published views uniquely fix an answer~\citep{Abiteboul1998,Nash2010}, leaving indeterminate archives unaddressed; and explorable uncertainty assumes independent weight intervals~\citep{Kahan1991,Bampis2021}, where a negative probe rules out only one candidate. Under coupled pairwise projections, a negative reply acquires cross-fiber deductive power: whenever an observed pair admits only two compatible completions, excluding one immediately certifies the other, even when that forced witness settles a query on a disjoint fiber.

A local query fixes two roles of a ternary relation and assigns preference grades to the third, returning the maximum over triples of the minimum of membership and preference grades. The tolerance $\eps$ governs how cross-fiber deductions interact with the preference scale: on $\{0,1/2,1\}$ at $\eps=1/4$, the estimate $1/4$ covers $\{0,1/2\}$ and $3/4$ covers $\{1/2,1\}$, whereas no single estimate covers $\{0,1\}$, so identifying which adjacent pair remains feasible suffices to settle the query without finding its exact score.

\paragraph{Main contributions}
Uniting max--min witness characterization with deterministic decision-tree complexity, certificate complexity, and combinatorial packing, we compare the minimum fixed cost $K_\eps$ against the optimal adaptive depth $D_\eps$ across all compatible tables (Table~\ref{tab:map}). Our contributions are threefold:
\begin{enumerate}
\setlength{\itemsep}{2pt}
\item \emph{Minimax verification baseline and preference-scale transitivity dichotomy} (Sections~\ref{sec:single}--\ref{sec:grades}; Theorems~\ref{thm:single}, \ref{thm:local}, \ref{thm:graded}, \ref{thm:switch}, and~\ref{cor:envelope}; Corollaries~\ref{cor:union}, \ref{cor:points}, and~\ref{cor:outside}; \appref{app:random}--\appref{sec:operators}). We characterize the exact minimax error at every read budget and the unique smallest nonadaptive plan for any query batch, showing that adaptivity yields no worst-case advantage for a single query or any batch of point queries ($D_\eps=K_\eps$), and generalizing this result to continuous monotone coordinate maps including max--product composition. For local query batches under exact binary projections (adaptive depth at most $d$, at most $h$ queries per fiber), we prove a sharp dichotomy on any finite scale containing zero and a grade above $2\eps$: the largest minimum fixed cost is $\Theta(d^2)$ when $2\eps$-proximity is transitive and $\Theta(d^2\min\{h,d\})$ otherwise (with graded views already reaching cubic separation at $\eps=0$). This jump occurs because optimal adaptive policies must probe selector positions strictly outside the minimum fixed plan; the same separation exponents persist for randomized policies with bounded failure probability.
\item \emph{Certificate--search separation, hardness, and index-only lower bounds} (Sections~\ref{sec:certificate}--\ref{sec:packing}; Theorems~\ref{thm:recursion}, \ref{thm:graphcert}, and~\ref{thm:packing}; Corollaries~\ref{cor:search} and~\ref{cor:hardness}). We separate post-hoc evidence from online discovery via two-row families where four replies always certify every score while optimal adaptive depth grows linearly in $h$. For graph-coupled single-orientation queries, we prove that computing $D_\eps$ is NP-hard and derive an exact dynamic-programming recursion deferring all free bits until the conflict graph is edgeless. Generalizing beyond graph constructions, we formulate an index-only integer program for simultaneous mandatory misses $B\le D\le K$ that bounds the worst-case adaptivity ratio $K/D$ on arbitrary binary pair-view archives without building a decision tree.
\item \emph{Online conditional verification and empirical validation} (Sections~\ref{sec:certificate} and~\ref{sec:experiments}; Proposition~\ref{prop:conditional}, Algorithm~\ref{alg:verify}). We design an $O(|C|)$-space online verification algorithm that maintains sharp conditional score bounds after every reply using count-and-XOR focal-row minimum updates and cross-row singleton propagation. Experiments on WD50K (100), JF17K, and MovieLens 100K confirm that conditional bound updates drive the bulk of read savings—far outweighing greedy or learned probe ordering—break even at microsecond-scale serial latencies, and show that retaining graded projections substantially lowers fixed verification budgets.
\end{enumerate}

\begin{table}[!ht]
\caption{Fixed cost $K_\eps$, adaptive depth $D_\eps$, and worst-case minimum certificate size $\max_f C_{\G,\eps}(f)$ over compatible tables $f$ for a query family $\G$. Here $T_g(\eps)$ denotes the critical set of tuples required by a fixed plan for query $g$, and $\gamma$ denotes the largest grade in the binary construction. The first two rows state general equalities; the next three summarize exact constructions on $m$ fibers with $h$ queries per fiber or on a graph with $q$ vertices, $e$ edges, and $k$ private entries per vertex, where $B$ denotes the maximum number of simultaneous mandatory misses.}
\label{tab:map}
\centering\small
\setlength{\tabcolsep}{3pt}
\begin{tabular*}{\linewidth}{@{\extracolsep{\fill}}lccc r@{}}
\toprule
Workload & Fixed $K_\eps$ & Adaptive $D_\eps$ & $\max_f C_{\G,\eps}(f)$ & Result\\
\midrule
One score & $|T_g(\eps)|$ & $K_\eps$ & $K_\eps$ & Thm.~\ref{thm:single}, Prop.~\ref{prop:onecert}\\
Point queries & Distinct active tuples & $K_\eps$ & $K_\eps$ & Cor.~\ref{cor:points}\\
Graded views, $\eps=0$ & $m(mh+h+m-1)$ & $3m+h-2$ & --- & Thm.~\ref{thm:graded}\\
Binary views, $\eps=\gamma/4$ & $m(m-1+mh)$ & $3m+h-3$ & $2m$ & Thm.~\ref{thm:switch}, Cor.~\ref{cor:search}\\
Graph, $\eps=0$ & $2e+qk$ & $[B,B+q-1]$ & $B$ & Prop.~\ref{prop:graph}, Thm.~\ref{thm:graphcert}\\
\midrule
\multicolumn{5}{@{}l}{\textit{Largest fixed cost with $D_\eps\le d$ for exact binary projections} (Theorem~\ref{cor:envelope})}\\
\multicolumn{5}{@{}l}{Transitive proximity $\quad\Theta(d^2)\qquad$ Nontransitive proximity $\quad\Theta(d^2\min\{h,d\})$}\\
\bottomrule
\end{tabular*}
\end{table}

Table~\ref{tab:map} separates exact costs on explicit extremal constructions from the general bounds holding across all admissible instances; in its bottom two rows, the finite scale contains zero and a grade exceeding $2\eps$, and proximity denotes absolute distance at most $2\eps$.

\paragraph{Organization}
Section~\ref{sec:related} reviews related work, and Section~\ref{sec:range} sets out the formal model and notation. Sections~\ref{sec:single}--\ref{sec:grades} establish the fixed-versus-adaptive separation across single queries, local batches, graded views, and finite preference scales. Sections~\ref{sec:certificate}--\ref{sec:packing} develop conditional score bounds, online verification, minimum certificates, the exact graph recursion, and the simultaneous-miss lower bound. Section~\ref{sec:experiments} reports the empirical evaluation, Section~\ref{sec:discussion} discusses practical implications and structural boundaries, and Section~\ref{sec:conclusion} concludes.

\section{Related work}\label{sec:related}
\paragraph{From solutions to answers}
Following Zadeh's foundational work on fuzzy relations and projections~\citep{Zadeh1971}, classical max--min fuzzy relation equation theory characterizes the greatest feasible solution and the family of minimal solutions~\citep{Sanchez1976,DiNola1989,KlirYuan1995,Yeh2008}. Subsequent studies extend this framework to generalized equations~\citep{Turunen2020}, isotone operations on complete lattices~\citep{Sun2021}, coupled systems~\citep{Stankovic2025}, and box-based minimal-solution enumeration~\citep{Lobo2025}. However, the same set of minimal solutions can induce vastly different verification costs: for binary variables $f_1,\ldots,f_{2p}$, the $p$ equations
\[
 \max(f_{2j-1},f_{2j})=1 \qquad (1\le j\le p)
\]
possess $2^p$ minimal solutions, yet a preference assigning identical grades within each pair determines the score immediately, whereas testing whether any first entry is present may require all $p$ probes.

Minimizing a max--min score subject to fuzzy constraints belongs to latticized linear programming~\citep{Wang1991,LiFang2009}. For a weighted product objective, \citet[Theorem~5]{Chen2024} assemble individual optima via their coordinatewise maximum; Proposition~\ref{prop:range} uses a cognate construction for clipped grades, where the minimizing table also serves as an adversarial input forcing any verification policy to distinguish multiple perturbations.

\paragraph{Information retained by projections}
Whereas a statement identifier preserves associations among arguments of a joint event~\citep{Noy2006}, projection can leave many compatible hypergraphs~\citep{Wang2024,Bresler2025}. Asking whether all compatible completions agree on a query is the classical problem of view determinacy~\citep{Abiteboul1998,Halevy2001,Nash2010}. For monotone score aggregation, \citet{Fagin2003} established instance-optimal threshold algorithms under sorted access, whereas pairwise projections provide only unordered marginal maxima and therefore require point probes. Similarly, instance-based determinacy in query pricing~\citep{Koutris2015} identifies supplementary replies on a fixed database, whereas an online auditor must discover those replies without knowing the underlying table.

\paragraph{The cost of acquiring evidence}
In decision-tree complexity, finding evidence can cost strictly more than the shortest certificate for the input~\citep{SaksWigderson1986,Buhrman2002}, and even a simplified read-once Boolean formula can force inspecting every variable~\citep{Amarilli2022}. For example, an all-zero input forces reading every bit of disjoint disjunctions, whereas the projections in Theorem~\ref{thm:common} exclude that input while keeping every coordinate relevant, allowing a negative reply to settle a disjoint disjunction.

In explorable uncertainty~\citep{Kahan1991,Erlebach2008} and its graph and hypergraph extensions~\citep{Bampis2021,Erlebach2023,ErlebachRounds2023}, each probe reveals an uncertain weight within a given interval. When intervals are independent, the table of lower endpoints minimizes every score simultaneously, forcing the full nonadaptive cost by Corollary~\ref{cor:union}. By contrast, an interval on a row maximum couples its entries because at least one must witness the lower bound; this coupling also makes the diameter used in active auditing~\citep{Yan2022} directly computable from the surviving witnesses.

\paragraph{Probabilities and inspection order}
Stochastic function evaluation compares expected costs under nonadaptive and adaptive orders~\citep{Hellerstein2022}, \citet{Drien2023} combine observed replies with learned probabilities to reduce oracle calls, and one-sided certification seeks positive evidence for a target already known to hold~\citep{Ghuge2026}. Here, by contrast, the target value is unknown and the stopping criterion must hold across all compatible tables (Table~\ref{tab:models}). Recent work on fuzzy and higher-arity queries~\citep{FuzzQE2022,NQE2023}, hypergraph prediction~\citep{HYPER2026}, path selection~\citep{Wang2025}, and graded embeddings~\citep{Li2026} motivates using learned scores to pick the next probe; to isolate the effect of probe ordering on the measured quantity~\citep{Gregucci2025}, we vary the inspection schedule while holding the stopping rule fixed.

\begin{table}[!ht]
\caption{Access to information and guarantees in the formulations compared here. The last column specifies what the procedure must establish.}
\label{tab:models}\centering\small
\setlength{\tabcolsep}{3pt}
\begin{tabular*}{\linewidth}{@{\extracolsep{\fill}}llll@{}}
\toprule
Problem & Known structure & Additional access & Guarantee or objective\\
\midrule
Fuzzy equations & Grade constraints & None & Extremal solutions\\
View determinacy & Database views & None & Invariant answer\\
Explorable uncertainty & Weight intervals & Weight probes & Comparison certificate\\
Stochastic evaluation & Input distribution & Variable tests & Expected test cost\\
This work & Pair maxima & Tuple probes & Worst-case depth, evidence\\
\bottomrule
\end{tabular*}
\end{table}

\section{Problem formulation}\label{sec:range}
Let $X$ be a nonempty finite set of role-labeled tuples. A table $f\in[0,1]^X$ assigns a membership grade $f_x$ to each tuple $x\in X$, and a known mask $g\in[0,1]^X$ assigns a preference $g_x$ to that tuple. Under the max--min composition rule for fuzzy relations \citep{Zadeh1965,Zadeh1971}, the score
\begin{equation}\label{eq:q}
 Q_g(f)=\max_{x\in X}\min(g_x,f_x)
\end{equation}
reaches a level $\alpha>0$ precisely when some tuple has both membership and preference at least $\alpha$. In Figure~\ref{fig:pairs}, membership records the existence of a paper and preference encodes its date.

Known observation masks $a_1,\ldots,a_r\in[0,1]^X$ (with coordinates $a_{ix}$) and bounds $0\le\ell_i\le h_i\le1$ ($1\le i\le r$) define the family of tables compatible with the observations,
\begin{equation}\label{eq:F}
 \F=\{f\in[0,1]^X:\ell_i\le Q_{a_i}(f)\le h_i,\ 1\le i\le r\}.
\end{equation}
Fixing two roles of a ternary table gives a \emph{fiber}, also called a row, such as $(a,b,*)$. A pairwise projection reports the maximum on every fiber of one orientation, so its observation masks are fiber indicators. We allow either an exact maximum or an interval containing it. An exact binary projection reports only zeros and ones, although the underlying entries may still take any value in the unit interval. For binary tables, both the entries and the observation masks and bounds take values in $\{0,1\}$.

For a finite family $\G$ of queries, a reader may inspect individual entries of $f$ at unit cost and reuse each reply across the family. A fixed plan chooses all inspected positions in advance, while an adaptive policy chooses its next position from the replies so far. A fixed order with early stopping has the same optimal worst-case cost as a fixed set because the first $k$ positions suffice whenever every run stops by step $k$. Skipping positions according to the replies constitutes an adaptive choice. We seek deterministic policies whose real-valued estimates have absolute error at most $\eps$ on every query and every compatible table. Table~\ref{tab:notation} collects the notation used to express these guarantees.

\begin{table}[!ht]
\caption{Notation for the observations, the inspection policy and the evidence left by a search.}
\label{tab:notation}
\centering\small
\begin{tabular*}{\linewidth}{@{\extracolsep{\fill}}ll@{}}
\toprule
Symbols & Meaning\\
\midrule
$X,\ f,\ g,\ Q_g(f)$ & Tuple domain, membership table, preference mask and max--min score\\
$a_i,\ \ell_i,\ h_i,\ r$ & Observation mask, lower/upper score bounds and number of observations\\
$\F,\ \G,\ \eps$ & Compatible tables, query family and absolute error tolerance\\
$n,\ q,\ [\cdot]_+,\ \mathbf 1\{\cdot\}$ & Tuple count $|X|$, query count $|\G|$, positive part $\max\{\cdot,0\}$ and indicator\\
\addlinespace[2pt]
$c_x,\ t_{gx}$ & Greatest feasible entry and its contribution to the upper score bound\\
$W_i,\ L_g,\ U_g$ & Eligible witnesses for row $i$ and the two attainable score endpoints\\
$R_b(g),\ T_g(\eps)$ & Minimax error with $b$ reads and positions required by a fixed plan\\
$K_\eps,\ D_\eps$ & Minimum fixed size and worst-case adaptive depth ($K=K_0$, $D=D_0$)\\
$h,\ \rho,\ F(d,h)$ & Queries per active fiber, fiber overlap and the bound for a depth-$d$ row\\
$\Lambda,\ \delta$ & Available preference grades and the admissible diameter $2\eps$\\
$A_\eps(d,h;\Lambda)$ & Largest minimum fixed cost at depth at most $d$ on the given scale\\
$C,\ \lambda_x$ & Join of positive binary projections and a residual lower bound on entry $x$\\
$P,\ Z,\ V_i$ & Hits, misses and remaining witnesses $W_i\setminus Z$ on a binary table\\
$L'_g,\ U'_g,\ \hat Q_g$ & Conditional score endpoints after probing and query estimate\\
$M_\eps(f),\ C_{\G,\eps}(f)$ & Mandatory positions and shortest $\eps$-certificate size ($C(f)=C_{\G,0}(f)$)\\
$N_g,\ H_g,\ B$ & Mandatory misses, winning-grade entries and max simultaneous misses\\
$G,\ d_i,\ \alpha(G)$ & Conflict graph, vertex degree and independence number\\
$n_0,\ n_{fc},\ t_0,\ t_{fc}$ & Cached/updated read counts and in-memory runtimes\\
$\eta,\ \xi,\ \tau$ & Failure probability, projection half-width and extra delay per read\\
\bottomrule
\end{tabular*}
\end{table}

\section{Minimax error for one query}
\label{sec:single}
We first characterize the exact attainable score interval for a single query and show that a fixed inspection order is minimax-optimal for one query and for any batch of point queries.

\subsection{Caps and witnesses}
To bound a score before any probes, we need to know how much each position can contribute and which positions can witness a lower bound. With $\min\varnothing=1$ and $\max\varnothing=0$, write
\begin{align}
 c_x&=\min_{i:\,a_{ix}>h_i}h_i,\qquad t_{gx}=\min(g_x,c_x),\label{eq:cap}\\
 W_i&=\{x:\min(a_{ix},c_x)\ge\ell_i\}\quad (\ell_i>0).
 \label{eq:w}
\end{align}
An upper bound $h_i$ restricts $f_x$ only when $a_{ix}>h_i$, so the upper constraints together give $f\le c$. Each positive lower bound requires some $x\in W_i$ with $f_x\ge\ell_i$. If every such set is nonempty, $c$ itself supplies all the witnesses and is the greatest feasible table. We assume this classical feasibility criterion for max--min relation equations \citep{Sanchez1976,DiNola1989,Yeh2008} holds throughout.

Raising entries up to their caps preserves feasibility, but there need be no least feasible table. For instance, $(1,0)$ and $(0,1)$ satisfy $\max(f_1,f_2)=1$ while their coordinatewise minimum fails it. We therefore choose witnesses to minimize the particular score of interest.

\begin{proposition}[Sharp score range]\label{prop:range}
On real-valued tables the attainable scores fill $[L_g,U_g]$, where
\begin{align}
 L_g&=\max_{i:\,\ell_i>0}\min\!\left(\ell_i,\min_{x\in W_i}g_x\right),
 & U_g&=\max_x t_{gx}. \label{eq:range}
\end{align}
\end{proposition}
\begin{proof}
Every witness for row $i$ contributes at least the corresponding term in $L_g$. To attain the bound, choose $x_i$ minimizing $g$ on $W_i$ for each positive row, and set $f^-_x=\max_{i:x_i=x}\ell_i$. This assigns zero to unused entries, including the entire table when no row is positive. The resulting table respects the caps and supplies every witness. Even when several rows choose the same entry, its contribution is at most $L_g$, since taking the minimum with $g_x$ distributes over a finite maximum. At the other extreme $c$ attains $U_g$, and continuity along the feasible segment from $f^-$ to $c$ gives all intervening scores.
\end{proof}

Binary observation masks and bounds make both constructions binary, so the same endpoints hold for binary tables even when $g$ is graded, although intermediate scores may be missing. With exact binary pair views the candidates form the join of the three positive projections. Deleting a candidate from that join preserves every view unless it is the sole completion of an observed pair, precisely the case in which its presence is forced.

\subsection{The cost of an error guarantee}
Given extreme scores $l,u$, the triangle inequality puts the worst error of any estimate at or above $(u-l)/2$. The midpoint attains this bound even if it is unavailable as a score, as in Figure~\ref{fig:pairs}, where $0.625$ lies between the only two possibilities, $0.25$ and $1$.

\begin{theorem}[Risk at every budget]\label{thm:single}
Order the possible contributions as $t_{(1)}\ge\cdots\ge t_{(n)}$, where $n=|X|$, and put $t_{(n+1)}=0$. Writing $[z]_+=\max\{z,0\}$, for any budget $b\in\{0,\ldots,n\}$ the minimax error is
\begin{equation}
 R_b(g)=\half [t_{(b+1)}-L_g]_+ .
 \label{eq:risk}
\end{equation}
Thus the smallest worst-case budget for tolerance $\eps\ge0$ is
\[
 K_g(\eps)=|\crit_g(\eps)|,
\]
where
\begin{equation}
 \crit_g(\eps)=\{x:t_{gx}>L_g+2\eps\}.
 \label{eq:T}
\end{equation}
One fixed order attains both bounds.
\end{theorem}
\begin{proof}
After reading the first $b$ entries, let $s$ be the largest observed contribution $\min(g_x,f_x)$, or zero if $b=0$. Since no unread term can exceed $t_{(b+1)}$, the score lies in
\[
 [\max(L_g,s),\ \max(s,t_{(b+1)})].
\]
Reporting its midpoint gives error at most~\eqref{eq:risk}.

To see why an adaptive order cannot improve this bound when $t_{(b+1)}>L_g$, run the policy on the minimizing table $f^-$ of Proposition~\ref{prop:range}. Since the budget leaves at least one of the first $b+1$ entries unread, we can raise that entry to its cap while preserving feasibility and increasing the score by at least $t_{(b+1)}-L_g$. Each probe depends only on the preceding replies, so the policy follows the same path on both tables and returns a common estimate whose error on at least one table is half the score difference or more. Solving~\eqref{eq:risk} for $b$ now yields~\eqref{eq:T}.
\end{proof}

An entry exactly $2\eps$ above the floor can be left unread because the midpoint covers both extremes. The same strict inequality determines which probes a batch of queries can share.

\begin{corollary}[Fixed sets and mandatory reads]\label{cor:union}
For a finite workload $\G$ under maximum absolute error, $\bigcup_{g\in\G}\crit_g(\eps)$ is the unique smallest sufficient fixed set. On each table $f$ every valid adaptive policy must inspect all members of
\begin{equation}
 M_\eps(f)=\bigcup_{g\in\G}\{x:t_{gx}>Q_g(f)+2\eps\}.
 \label{eq:M}
\end{equation}
\end{corollary}
\begin{proof}
The union suffices by Theorem~\ref{thm:single}, and omitting any member leaves a minimizing table for the corresponding query indistinguishable from the table obtained by raising that entry to its cap. Starting instead from $f$, the same change separates the scores by more than $2\eps$ precisely for the positions in~\eqref{eq:M}.
\end{proof}

With positive entry costs, summing over the critical set or its union gives the optimal cost at a prescribed tolerance for one query or a fixed batch plan, respectively.

\minihead{Common minimizing tables}
Write $K_\eps$ for the smallest fixed size and $D_\eps$ for the minimum worst-case depth for $q$ simultaneous queries. A joint policy must handle each output separately, while a fixed plan can combine the individual sets, giving
\begin{equation}
 \max_{g\in\G}|T_g(\eps)|\le D_\eps\le K_\eps\le qD_\eps .
 \label{eq:qbound}
\end{equation}
If a single table attains every $L_g$, its mandatory set is the entire union and $K_\eps=D_\eps$. We can test this condition by adding $Q_g(f)\le L_g$ for all $g$ to~\eqref{eq:F}.

For the threshold decision $Q_g(f)\ge\theta$ with $0<\theta\le1$, the projections settle the answer unless $L_g<\theta\le U_g$. In this remaining case the positions with $t_{gx}\ge\theta$ suffice, and we include equality because merely reaching the threshold reverses the decision on the minimizing table.

\begin{corollary}[A batch of point queries]\label{cor:points}
If each $g\in\G$ is supported on a single tuple $x(g)$, then
\[
 D_\eps=K_\eps
 =\bigl|\{x(g):g\in\G,\ U_g-L_g>2\eps\}\bigr|.
\]
\end{corollary}
\begin{proof}
On the greatest feasible table $c$, each point query attains $U_g$. For any $g$ with $U_g-L_g>2\eps$, take a table attaining $L_g$ and raise every entry except $x(g)$ to its cap. This preserves feasibility and the score, producing a table that differs from $c$ only at $x(g)$. Skipping this position on $c$ would give identical replies on two inputs whose scores admit no common estimate. Thus the run on $c$ forces all the indicated positions, and reading each once suffices because a midpoint covers every remaining score.
\end{proof}

For a point query, the full table of caps forces the auditor to check a particular tuple. For a maximum over many tuples, a single hit can settle the score. The next section shows how an index can guarantee such a hit in one row whenever a search fails in another. The freedom to raise individual entries is essential here. \appref{sec:operators} shows how a count constraint can invalidate the argument and how it extends to monotone coordinate maps.

\section{The cost of local queries}
\label{sec:local}
Throughout Sections~\ref{sec:local} and~\ref{sec:grades}, we observe all three pair views of a ternary table, with one interval per pair, and study batches of local queries coupled across disjoint fibers. Each \emph{local} query has its mask supported on one fiber, to which we assign the query. For exact answers write $K=K_0$, $D=D_0$ and call a fiber active if an assigned query has $U_g>L_g$.

Let $h$ be the largest number of queries assigned to an active fiber and $\rho$ the largest number of active fibers through one entry. Thus $\rho\le3$, or $\rho\le1$ for a single orientation, and $h=\rho=K=D=0$ if no fiber is active.

\minihead{Binary observations and real replies}
Under exact binary views, binary tables already determine both worst-case costs. To see why, simulate a binary policy on a real table by reporting one precisely when the reply equals one. In any real completion keep these simulated bits and round the unread entries in two ways, testing equality to one and testing positivity. Both binary tables preserve all unit witnesses and zero caps. For each query, taking the maximum of each binary score with the largest actual probed contribution $s$ brackets the real score. Applying $z\mapsto\max(z,s)$ to the binary estimate therefore preserves its error guarantee, since the map cannot increase distances. The reverse bounds follow by restriction to binary inputs.

\subsection{Disjoint searches can share information}
\label{sec:construction}
When searching over one role with the other two fixed, we can grade a possible filler $a$ by its number $d(a)$ of distinct neighbors, counted separately in the other two roles. The \emph{common} grade used in our archive experiments is
\begin{equation}
 g_{\rm c}(a)=\min\{8,\lfloor\log_2 d(a)\rfloor\}/8
 \label{eq:common}
\end{equation}
on candidates in the fiber and zero elsewhere. Suppose two rows have distinct sets of candidates, but the projections require at least one of two entries of the highest grade, one in each row, to be present. Inspecting one entry then settles its own row on a hit and the other row on a miss. By arranging such a choice for every pair of rows, we can leave just one row to bear the cost of a full search.

For example, take four rows with four private candidates each. A fixed plan must allow for all seven high-grade candidates in each row. An adaptive search can eliminate three rows in three reads and finish the fourth in seven. The following construction realizes this $28$ versus $10$ comparison using only pairwise maxima.

\begin{theorem}[Disjoint common queries]\label{thm:common}
For integers $q\ge2$ and $k\ge1$, some binary table has exact pair views and $q$ disjoint common queries of one orientation for which, whenever $0\le\eps<1/16$,
\begin{equation}
 K_\eps=q(q-1+k),\qquad D_\eps=2q-2+k.
 \label{eq:commoncost}
\end{equation}
For fixed $q$ the ratio approaches $q$ as $k$ grows.
\end{theorem}

\begin{proof}
Take triples $(a,b,c)$ with $b\in\{0,1\}$ and $c\in\{0,\ldots,q\}$. Each first-role label $a$ admits both values of $b$ and a set $J(a)$ of values of $c$. Give each $i$ an anchor $J(h_i)=\{i\}$, including $i=0$. For $1\le i<j\le q$ let $J(s_{ij})=\{i,j\}$, and for each $i>0$ add $k$ private labels with $J(z_{it})=\{0,i\}$.

The views of all admissible triples have exactly these triples as their join. Each anchor must occur with both values of $b$, supplying both pairs $(b,i)$. Every other label forms a two-by-two binary matrix with no empty row or column. Thus for $e=\{i,j\}$, setting $x_{e,i}=f(s_{ij},0,i)$ and $x_{e,j}=f(s_{ij},0,j)$, these entries satisfy
\begin{equation}
 x_{e,i}\lor x_{e,j}=1.
 \label{eq:incidence}
\end{equation}
Any such incidences and arbitrary bits $f(z_{it},0,i)$ extend to a feasible table by filling all remaining candidates with ones.

Query $i$ fixes $(b,c)=(0,i)$ for $1\le i\le q$. The anchor has degree three and grade $1/8$, while all other labels have degree four and grade $2/8$. Each row separately can score $1/8$ by setting all $q-1+k$ non-anchor entries to zero. Since $2\eps<1/8$, Corollary~\ref{cor:union} counts all these disjoint sets.

For two unresolved indices $i,j$, probing $x_{e,i}$ settles $i$ on a hit and $j$ on a miss by~\eqref{eq:incidence}. After $q-1$ eliminations at most $q-1+k$ reads settle the remaining row.

Conversely, on the full join a valid tree must visit every queried row, since zeroing all high-grade cells in an unvisited row changes its score without changing the replies. When we make this change in the last row visited, at least $q-1$ probes have already taken place outside it and their replies remain unchanged. The policy must now read all $q-1+k$ zeros in that row because raising any one of them changes the score by $1/8$, bringing the total to at least $2q-2+k$.
\end{proof}

This elimination resembles tournament search \citep{BRS1997,Dey2017,Maiti2024}, although a hit leaves the opposite incidence unknown because $(1,1)$ is allowed. The experiments also use the complementary grade and all three orientations.

At $\eps=1/16$ the estimate $3/16$ covers both possible scores, whereas below this threshold both costs grow with $k$ and their ratio approaches $q$. The restriction to a single fiber will matter in the next result, since queries spanning several blocks can have logarithmic depth in the number of outputs (\appref{app:address}).

\subsection{Upper bounds from first-visit depth}
\label{sec:firstvisit}
The last row in the preceding proof retains its full uncertainty until the tree reaches it. More generally, a late first visit leaves little time to inspect a row, which limits the number of positions its queries can require in a fixed plan. For tolerance $\eps$ count a query as active when $U_g-L_g>2\eps$ and define $h,\rho$ as before on fibers carrying active queries. Put
\[
 F(d,h)=\sum_{a=0}^{\min(d,h)-1}(d-a).
\]
The successive terms $d,d-1,\ldots$ reflect how much depth remains as probes separate groups of masks that share a minimizing input.

\begin{theorem}[Local verification at any tolerance]\label{thm:local}
For interval pair views on real tables and local queries, writing $n=D_\eps$, we have
\begin{equation}
 K_\eps\ \le\ \rho\sum_{d=1}^{n} F(d,h)
 \ \le\ \rho\min\left\{h\binom{n+1}{2},\binom{n+2}{3}\right\}.
 \label{eq:graded}
\end{equation}
For exact binary pair views the sharper bound
\begin{equation}
 K_\eps\le \rho\min\{h,2\}\binom{n+1}{2}
 \label{eq:quad}
\end{equation}
holds on binary or real tables if each active query $g$ on a fiber $B$ satisfies
\begin{equation}\label{eq:gap}
 v_g-u_g>2\eps,\quad
 v_g=\min_{x\in T_g(\eps)}g_x,\quad
 u_g=\max_{x\in W_B\setminus T_g(\eps)}g_x .
\end{equation}
where
\[
 W_B=\{x\in B:c_x=1\}.
\]
The gap holds whenever $T_g(\eps)=T_g(0)$ for every active query, in particular for exact answers.
\end{theorem}

The two bounds differ in what a verifier can force on one input. If two groups of queries can each force all their critical reads together, their combined cost is at most twice the remaining depth. Without the grade gap, different queries can require different witnesses, and each successive choice consumes another unit of that depth. A single mask per fiber therefore gives a quadratic bound at every tolerance. To see what additional masks can cost, fix the entries outside one fiber $B$ at their caps. Every feasible table allows this increase without changing any score assigned to $B$, so each such score retains its full range.

\minihead{The remaining constraints}
Any other fiber meets $B$ in at most one position. If the outside entries cannot witness its lower bound, the intersection must do so. Taking the strongest such requirement $\lambda_x$ at each position, or zero if none applies, together with the observed lower bound $\ell_B$ on fiber $B$, gives the exact residual domain
\begin{equation}
\lambda_x\le f_x\le c_x\quad(x\in B),\qquad \max_{x\in B} f_x\ge\ell_B .
 \label{eq:box}
\end{equation}
The last inequality is redundant if some $\lambda_x\ge\ell_B$. After any further probe the remaining domain has the same form, dropping this inequality if the reply supplies a witness.

\begin{lemma}[Successive witnesses]\label{lem:triangular}
If a policy estimates $h$ scores on~\eqref{eq:box} within $\eps$ in at most $d$ probes, the union of their critical sets has size at most $F(d,h)$. Each score may include a known constant in its outer maximum and uses its minimum on the current domain in~\eqref{eq:T}.
\end{lemma}
\noindent\textit{Proof idea.}\enspace Group the queries whose minimum can be attained with the first probed position as a witness. They jointly force at most $d-1$ other reads. For the remaining queries, some other position can supply the witness. Setting the first entry to its lower bound thus preserves their minima and leaves a smaller problem. The induction and the proof of the next lemma appear in \appref{app:technical}.

\minihead{Refinement for exact binary projections}
Write $S_B$ for the critical union of the active queries on $B$. A gap between critical and remaining grades lets us force several sets together even when the scores have no common minimizer.

\begin{lemma}[Simultaneous forcing]\label{lem:shared}
Under the binary refinement of Theorem~\ref{thm:local}, any subfamily on $B$ whose critical union $S$ is a proper subset of $W_B$ admits a single input in~\eqref{eq:box} forcing every probe in $S$.
\end{lemma}
\noindent\textit{Proof idea.}\enspace Leaving one eligible witness outside $S$ allows every position in $S$ to be set to zero. The gap then makes each of these zeros indispensable.

\begin{proof}[Proof of Theorem~\ref{thm:local}]
On the greatest table $c$ an optimal tree must visit each active fiber, since a minimizing input agreeing with $c$ outside an unvisited fiber would change a score by more than $2\eps$ without changing the replies. If probe $j$ first visits $B$, every input in~\eqref{eq:box} shares the preceding $j-1$ replies. Supplying known outside replies for free leaves a tree of depth at most $d=n-j+1$, whence $|S_B|\le F(d,h)$ by Lemma~\ref{lem:triangular}.

In the binary refinement a proper union has size at most $d$ by Lemma~\ref{lem:shared}. If $S_B=W_B$, take an inclusion-minimal cover by critical sets. No single set suffices, since a unit witness for a minimizing table lies outside that query's critical set. Splitting the cover into two nonempty parts gives two proper unions of size at most $d$ each, hence
\[
 |S_B|\le d\min\{h,2\}.
\]

At most $\rho$ fibers receive their first visit at any probe, so summing over $j$ and applying Corollary~\ref{cor:union} gives the bounds, using
\[
 F(d,h)\le hd \qquad\text{and}\qquad F(d,h)\le \frac{d(d+1)}{2}.
\]
\end{proof}

Taking $k=q$ in Theorem~\ref{thm:common} attains the quadratic order. The next two constructions show how graded observations and a positive tolerance can each invalidate the argument with two proper unions.

\section{Dependence on preference scales and tolerance}\label{sec:grades}
We now match the quadratic and cubic upper bounds of Section~\ref{sec:local} with lower bounds and identify the exact criterion—failure of transitivity for $2\eps$-proximity on the preference scale—that separates the two regimes.

\subsection{A construction attaining the cubic bound}
\label{sec:cubic}
The cubic construction uses three independent choices. A fixed plan must cover every row, every group within a row and every entry within a group. An adaptive search pays for these choices in succession. A position capped at $1/2$ can change a score without witnessing a row maximum of one. By assigning a separate group of these positions to each possible witness, we can make the choice of witness determine which group still needs inspection.

\begin{theorem}[Graded construction]\label{thm:graded}
For integers $m,h\ge2$ there are exact graded pair views of a ternary table with $m$ disjoint active fibers and $h$ queries per fiber such that
\begin{align}
 K &=m(mh+h+m-1), \label{eq:kgrade}\\
 D &=3m+h-2. \label{eq:dgrade}
\end{align}
The costs persist for $0\le\eps<1/4$ and attain the cubic order in~\eqref{eq:graded} when $h=m$.
\end{theorem}
\noindent\textit{Proof idea.}\enspace Each row $i$ has $m-1$ pair entries $x_{ij}$, $h$ selectors $s_{ia}$ and $h$ groups of $m$ data entries $z_{iak}$. The projections impose $\max(x_{ij},x_{ji})=1/2$ and require a unit selector in each row. Query $a$ takes the maximum over the pair entries, every selector except $s_{ia}$ and data group $a$, clipped at $1/2$. All entries occur in the fixed plan. A pair probe eliminates one row, and a unit selector in the last row leaves only its own data group to inspect. The construction and matching lower bound appear in \appref{app:technical}.

For $m=h=2$ the fixed plan has 14 entries and the optimal search has depth six, although a later reply $x_{21}=0$ can make an earlier observation $x_{12}=1/2$ redundant as evidence.

\subsection{A change of order with binary views}
\label{sec:switch}
Binary projections give every candidate the same cap. Tolerance can still separate the role of a selector from the role of a data entry. At the middle tolerance below, learning which selector is present settles $h-1$ queries at once. A selector can carry too little weight to require a fixed probe yet reveal which group to inspect, even when the mask has just two positive grades.

\begin{theorem}[A tolerance threshold on a binary index]\label{thm:switch}
For integers $m,h\ge2$ and $0<\gamma\le1$, there are exact binary pair views and $h$ local masks per row on $m$ disjoint fibers, with grades in $\{0,\gamma/2,\gamma\}$, such that
\begin{equation}
(K_\eps,D_\eps)=
\begin{cases}
\bigl(m(m-1+h+mh),\ 2m+h+mh-2\bigr),&0\le 2\eps<\gamma/2,\\
\bigl(m(m-1+mh),\ 3m+h-3\bigr),& \gamma/2\le 2\eps<\gamma,\\
(0,0),& \gamma\le 2\eps .
\end{cases}
\label{eq:switch}
\end{equation}
Both binary and real-valued tables with these pair maxima have the stated costs.
\end{theorem}
\noindent\textit{Proof idea.}\enspace In the binary construction each permitted position has cap one and $\max(x_{ij},x_{ji})=1$. Query $a$ assigns $\gamma$ to the pair positions and group $a$, zero to its own selector and $\gamma/2$ to the rest of the row. At high precision even a contribution of $\gamma/2$ can reverse the decision to stop. In the middle range, after $m-1$ eliminations the verifier spends at most $m-1$ probes on the surviving pair entries, $h-1$ on selectors and $m$ on one data group. This gives $3m+h-3$. The proof in \appref{app:technical} shows why the verifier must pay for every group whose selector remains possible.

\begin{figure}[!ht]
\centering
\includegraphics[width=\linewidth]{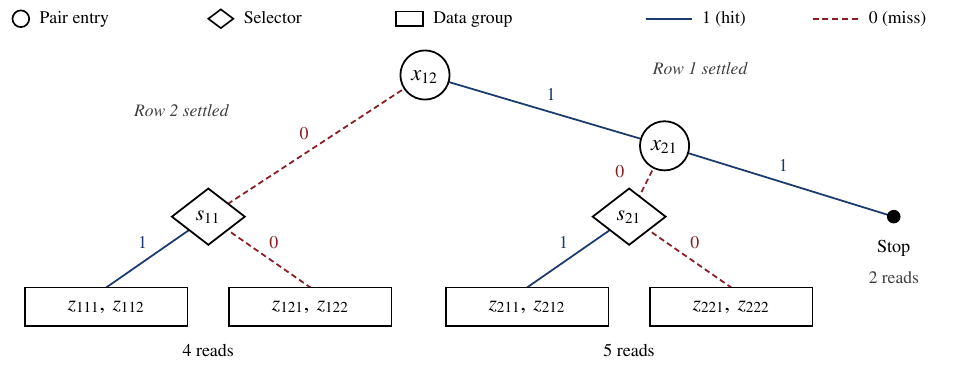}
\caption{Optimal decision tree on binary inputs at tolerance $\eps=1/4$ ($m=h=2$, $\gamma=1$). Diamonds denote selector probes outside the minimum fixed plan; leaves indicate the two-entry data group read upon selecting a row. Two consecutive hits on pair entries settle all four scores in two reads.}
\label{fig:tree}
\end{figure}

With $m=h=2$ and $\gamma=1$, raising $\eps$ from zero to $1/4$ lowers $(K_\eps,D_\eps)$ from $(14,8)$ to $(10,5)$. In Figure~\ref{fig:tree} a miss at $x_{12}$ implies $x_{21}=1$, whereas a hit leaves $x_{21}$ to be checked. The diamonds select the data group in the remaining row. Consequently, an optimal adaptive policy must probe selector positions that lie strictly outside the minimum fixed plan.

\begin{corollary}[The cost of restricting the probe set]\label{cor:outside}
In the middle case of Theorem~\ref{thm:switch}, restricting probes to the smallest fixed plan gives optimal worst-case depth
\[
 2(m-1)+hm .
\]
When $h=m$, its ratio to $D_\eps$ grows linearly in $m$.
\end{corollary}
\begin{proof}
Follow the cap table until the final row receives its first probe, after at least $m-1$ probes elsewhere. Answer zero in that row. With selectors unavailable, a sole unit selector could occupy any of the $h$ positions. For each possible index $a$, raising an unread pair entry or a member of group $a$ would change query $a$ from zero to $\gamma$. This forces all $hm$ data entries and $m-1$ pair entries in the final row. Conversely, after elimination and a scan of all pair and data positions in the remaining row, the unknown terms contribute at most $\gamma/2$, leaving at most that much uncertainty.
\end{proof}

The restriction raises the depth in Figure~\ref{fig:tree} from five to six. At a data leaf the unrestricted policy reports one for the selected score if either entry is one and $1/4$ otherwise, with $3/4$ for the other score on that row.

\subsection{A criterion for a fixed set of grades}
\label{sec:alphabet}
For fixed masks the critical sets eventually stabilize as $\eps$ decreases to zero. Theorem~\ref{thm:switch} lets us scale the grades with the tolerance, but an archive may prescribe a finite scale. Two grades at distance at most $2\eps$ admit a common estimate. We ask whether this property passes from one pair to another along a chain of three grades, since a failure at the middle grade gives a selector just enough freedom to redirect the search.

\begin{theorem}[Quadratic and cubic verification costs]\label{cor:envelope}
Fix $\delta=2\eps$ and a finite $\Lambda\subset[0,1]$ containing zero. Among ternary instances with exact binary pair views, local masks valued in $\Lambda$, $D_\eps\le d$ and at most $h$ queries per fiber, let $A_\eps(d,h;\Lambda)$ be the largest $K_\eps$. It vanishes when $\max\Lambda\le\delta$. Otherwise, for integers $d\ge8$ and $h\ge1$,
\[
 A_\eps(d,h;\Lambda)=
 \begin{cases}
 \Theta(d^2), &\text{if } |u-v|\le\delta \text{ is transitive on }\Lambda,\\
 \Theta(d^2\min\{h,d\}), &\text{otherwise}.
 \end{cases}
\]
Both orders hold with absolute constants for binary and real tables, with disjoint queried fibers of one orientation sufficient for the lower bounds.
\end{theorem}
\begin{proof}
The relation $u\sim v$ defined by $|u-v|\le\delta$ fails transitivity exactly when three grades satisfy
\begin{equation}\label{eq:triple}
 \alpha<\beta<\gamma,\qquad
 \max\{\beta-\alpha,\gamma-\beta\}\le\delta<\gamma-\alpha.
\end{equation}
Indeed, the grade within $\delta$ of both extremes must lie strictly between them, since otherwise the greater of its two distances would exceed $\delta$. For any active query, Proposition~\ref{prop:range} gives $L_g\in\Lambda$, and the definition of the critical set gives $u_g\le L_g+\delta<v_g$. If $v_g-u_g\le\delta$, the grades $L_g,u_g,v_g$ would therefore form precisely the triple in~\eqref{eq:triple}. Transitivity rules out this possibility and yields~\eqref{eq:quad}, while~\eqref{eq:graded} and $\rho\le3$ give the general upper bound.

Put $m=\lfloor d/4\rfloor$ and use the binary index of Theorem~\ref{thm:switch} with two selectors per row. One mask per row, of weight $\max\Lambda$ on its pair entries and first data group and zero elsewhere, has minimum zero. The fixed plan costs $m(2m-1)$ while elimination and a final scan need at most $3m-2$ probes, giving the quadratic lower bound even at $h=1$.

When~\eqref{eq:triple} holds and $h\ge2$, use $r=\min(h,m)$ selectors and queries per row. Replace the three on-row weights $0,\gamma/2,\gamma$ of Theorem~\ref{thm:switch} by $\alpha,\beta,\gamma$ respectively, keeping zero off the row. A unit witness guarantees a floor of $\alpha$, attained with selector $a$ alone for query $a$. Only the pair entries and designated group are critical, so $K_\eps=m(m-1+rm)$.

Under the same elimination and selector probes as in the middle case, every unselected query in the remaining row scores in $[\beta,\gamma]$. If $v$ is the largest observed contribution at weight $\gamma$ for the selected query, its score lies in $[\max\{v,\alpha\},\max\{v,\beta\}]$. Both widths are at most $\delta$, giving
\[
 D_\eps\le 3m+r-3\le d, \qquad m\ge \frac{d}{8}, \qquad r\ge \frac{\min(h,d)}{8},
\]
and the claimed order follows.
\end{proof}

\begin{figure}[!ht]
\centering
\includegraphics[width=\linewidth]{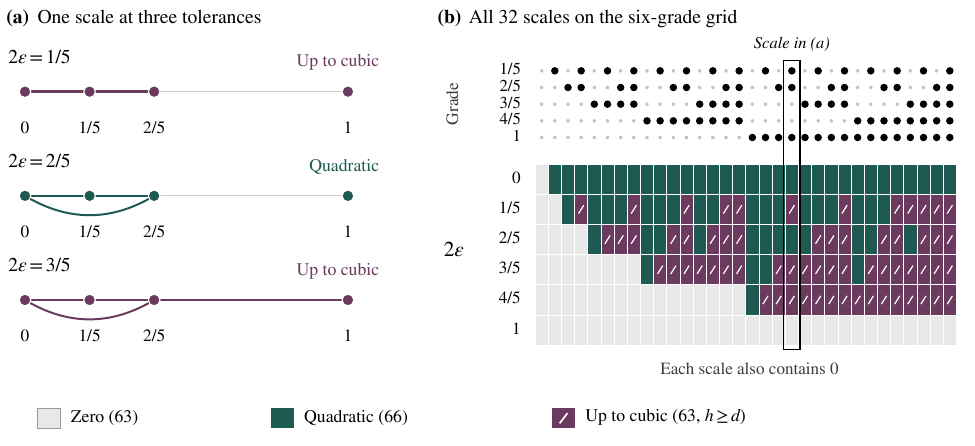}
\caption{Asymptotic verification regimes on the six-grade grid (Theorem~\ref{cor:envelope}). (a)~Proximity graphs for $\Lambda=\{0,1/5,2/5,1\}$ at three diameters $2\eps$. (b)~Classification of all 32 scales containing $0$ across six diameters ($192$ combinations); filled circles indicate included grades, the framed column marks the scale in~(a), and slashes denote nontransitive combinations attaining $\Theta(d^2\min\{h,d\})$.}
\label{fig:phase}
\end{figure}

\paragraph{Non-monotone regime transitions on finite scales}
Figure~\ref{fig:phase} shows why a single threshold in the error tolerance cannot describe all finite scales. Take $\Lambda=\{0,1/5,2/5,1\}$. At diameter $1/5$ the middle grade $1/5$ connects zero to $2/5$, yet the extremes remain distinguishable. At $2/5$ the three lower grades form one class and the top grade stands alone. At $3/5$ the grade $2/5$ connects zero to one, so transitivity fails again. For $h\ge d$ the extremal orders are therefore cubic, quadratic and cubic. On a fixed instance the required number of reads is nonincreasing in the tolerance. The extremal comparison changes because more instances meet the depth constraint $D_\eps\le d$.

On binary tables every score belongs to $\Lambda$. Under transitivity a transcript admits an estimate for each query exactly when its possible scores all lie in one equivalence class of $\sim$. Replacing each grade by the least member of its class preserves weak order and commutes with the maximum, so the same transcripts determine the recoded scores exactly.

At exact precision the relation is equality, and with just one positive grade it remains transitive at every tolerance. On $\{0,1/2,1\}$ it first fails at $\eps=1/4$. For unrestricted masks any $0<\eps<1/2$ admits~\eqref{eq:triple} with $\gamma=\min(1,4\eps)$, $\beta=\gamma/2$ and $\alpha=0$. Graded \emph{views} already give the larger order at zero tolerance by Theorem~\ref{thm:graded} with $r$ queries per row for $h\ge2$.

\section{Conditional bounds and certificates}
\label{sec:certificate}
Although the optimal initial probe depends on instance structure, exact binary pair views yield sharp online stopping criteria and exact bounds on minimum post-hoc certificates for any binary table. Let $C$ be the join of the positive projections, so a feasible support is any subset of $C$ meeting every positive row $W_i$. For the sets $P$ of observed hits and $Z$ of observed misses, write $V_i=W_i\setminus Z$.

\subsection{Sharp bounds after every lookup}
\begin{proposition}[Conditional range]\label{prop:conditional}
A transcript with disjoint $P,Z\subseteq C$ is consistent if and only if every $V_i$ is nonempty, in which case the lowest and highest compatible scores are
\begin{align}
 L'_g&=\max\left\{\max_{x\in P}g_x,\ \max_i\min_{x\in V_i}g_x\right\},\label{eq:post}\\
 U'_g&=\max_{x\in C\setminus Z}g_x. \nonumber
\end{align}
\end{proposition}
\begin{proof}
Every consistent support contains $P$ and meets each $V_i$, which gives the lower bound and rules out an empty $V_i$. When all these sets are nonempty, adjoining a minimum-grade member of each to $P$ gives a support attaining the lower bound for $g$. The entire set $C\setminus Z$ attains every upper bound simultaneously.
\end{proof}
A miss can raise the lower bound for a local query on row $j$ in two ways. Within $V_j$, removing the entry of grade $0.2$ from a row with grades $1,1,0.2$ certifies a score of one. A different row meets $W_j$ at most once, so it can supply a positive minimum only when that intersection is its sole survivor. For example, if every pair in a binary cube is present, a miss at $(0,0,0)$ certifies a hit at $(0,0,1)$ even for a query assigning the first entry grade zero.

\par\smallskip\noindent
\begin{minipage}{\linewidth}
\small\linespread{1.00}\selectfont\setlength{\parindent}{0pt}
\refstepcounter{algorithm}\label{alg:verify}
\hrule\smallskip
\textbf{Algorithm \thealgorithm}\quad Verification of local scores from binary pair views\par
\smallskip\hrule\smallskip
\textit{Input}\quad $C$, positive rows $W_i$, ordered local masks $\G$, $\eps$, binary oracle, scheduler and tie order.\par
\textit{Output}\quad Estimates $\hat Q_g$ within $\eps$ of each score and transcript $(P,Z)$.\par
\smallskip
\def\algstep#1#2{\par\hangindent=\dimexpr1.9em+#2em\relax\hangafter=1\noindent\makebox[1.4em][r]{\textit{#1}}\hspace{.5em}\hspace{#2em}}
\algstep{1}{0} Set $P=Z=\varnothing$, $V_i=W_i$ and $\mathcal R=\G$. Store the count and XOR of the IDs in each $V_i$.
\algstep{2}{0} Compute~\eqref{eq:post} for all queries.
\algstep{3}{0} \textbf{while} $\mathcal R\ne\varnothing$ \textbf{do}
\algstep{4}{1.2} Set $S=\{g\in\mathcal R:U'_g-L'_g\le 2\eps\}$. Save $\hat Q_g=(L'_g+U'_g)/2$ for $g\in S$.
\algstep{5}{1.2} Remove $S$ from $\mathcal R$. If $\mathcal R=\varnothing$, \textbf{break}.
\algstep{6}{1.2} Set $A_g=\{x\in C\setminus Z:g_x=U'_g\}$ for each $g\in \mathcal R$.
\algstep{7}{1.2} \textbf{if} the scheduler is sequential \textbf{then}
\algstep{8}{2.4} Take the first remaining $g$ and choose the highest-priority $x\in A_g$.
\algstep{9}{1.2} \textbf{else}
\algstep{10}{2.4} Choose $x$ maximizing $|\{g\in\mathcal R:x\in A_g\}|$, breaking ties by priority.
\algstep{11}{1.2} \textbf{end if}
\algstep{12}{1.2} \textbf{if} the probe returns $f_x=1$ \textbf{then}
\algstep{13}{2.4} Add $x$ to $P$.
\algstep{14}{1.2} \textbf{else}
\algstep{15}{2.4} Add $x$ to $Z$. Remove $x$ from its three rows and update their counts and XORs.
\algstep{16}{2.4} For each new singleton, recover its surviving ID from the updated XOR.
\algstep{17}{1.2} \textbf{end if}
\algstep{18}{1.2} Refresh endpoints for queries affected by the reply, changed rows or new singletons.
\algstep{19}{0} \textbf{end while}
\algstep{20}{0} \textbf{return} $(\hat Q_g)_{g\in\G}$ and $(P,Z)$.
\par\smallskip\textit{Cost}\quad At most $K_\eps$ probes and, for a scan, $O(|C|+s+q)$ space with $s$ nonzero mask entries and $q$ queries.
\par\smallskip\hrule
\end{minipage}
\par\smallskip
An entry selected by Algorithm~\ref{alg:verify} must be unread because misses have been removed and a known hit at $U'_g$ would already settle $g$. Its presence in $C\setminus Z$ and absence from every minimizing support explain why the reply can matter. Moreover, $U'_g>L'_g+2\eps\ge L_g+2\eps$ places the entry in the original fixed plan, so either policy makes at most $K_\eps$ probes. Since each reply narrows the set of completions, saved estimates remain valid, and the sequential scan can defer endpoint evaluations until a query reaches the head of the order.

\minihead{Maintaining the bounds}
Since each position belongs to three rows, we can maintain a count and the exclusive-or of surviving integer identifiers per row in $O(|C|)$ space. Each deletion updates three counts and three exclusive-ors. When a deletion leaves a count of one, the exclusive-or identifies the survivor. A forced hit creates no new restrictions on the remaining positions, so propagation stops there.

For each query we store only the entries of $T_g(0)$. The focal minimum can rise above $L_g$ only when the surviving stored entries account for the full surviving row count. One pass over the list then gives the minimum along with the highest remaining grade, direct hits and singletons in the two other orientations. Evaluating a query on demand thus costs $O(1+|T_g(0)|)$ time, and the scan uses $O(|C|+s+q)$ space for an explicit join and $s$ nonzero mask entries.

The greedy implementation indexes masks by row and position. A deletion can raise a minimum even when the deleted position was omitted from the stored list, so we refresh every mask on the changed rows as well as queries affected by hits or new singletons. Refreshing a set of affected masks $J$ takes
\[
 O\!\left(\sum_{g\in J}\bigl(1+|T_g(0)|\bigr)\right)
\]
time before heap operations, each logarithmic in the current heap size including stale entries.

\minihead{Residual cost}
For real-valued tables, a reply below a row maximum can eliminate a witness. Encoding each reply as an exact singleton observation gives the conditional endpoints by Proposition~\ref{prop:range} for both table types. Given the inspected positions $R$ and the new floor $L'_g$, the optimal number of further probes for one query, fixed or adaptive, is
\[
 \left|\{x\notin R:\min(g_x,c_x)>L'_g+2\eps\}\right|.
\]
Each inspected contribution is at most $L'_g$ and all unread caps remain unchanged, so Theorem~\ref{thm:single} applies directly. The union gives the minimum fixed continuation for a batch, although an adaptive policy can benefit from probing outside it by Corollary~\ref{cor:outside}.

\subsection{The least evidence on one archive}
To distinguish the cost of finding evidence from the number of replies it contains, suppose we already know $f$ when selecting the evidence. An $\eps$-certificate is a set of positions whose replies on $f$ admit one estimate per query valid to within $\eps$ on every consistent completion. Write $C_{\G,\eps}(f)$ for its minimum size, or $C_{g,\eps}(f)$ for one query. Every terminal transcript supplies such a certificate.
\begin{proposition}[One score]\label{prop:onecert}
In~\eqref{eq:F}, let $y=Q_g(f)$ and $N=\{x:t_{gx}>y+2\eps\}$. If $l_N,u_N$ are the sharp endpoints after reading $N$ on $f$ and $\mathbf 1\{\cdot\}$ denotes the indicator function, then
\begin{equation}\label{eq:certificate}
 C_{g,\eps}(f)=|N|+\mathbf 1\{u_N-l_N>2\eps\}.
\end{equation}
For exact answers on binary tables with binary pair views, letting $N_g=\{x\in C:g_x>y\}$ gives
\[
 C_{g,0}(f)=|N_g|+\mathbf 1\{y>L_g\}.
\]
\end{proposition}
\begin{proof}
By Corollary~\ref{cor:union} every certificate contains $N$, and once these replies are known we can use the midpoint if $u_N-l_N\le2\eps$. A wider interval requires at least one more reply and implies $l_N<y$ because the remaining caps give $u_N\le y+2\eps$. Every position attaining $y$ must then be unread, since observing such a contribution would have raised the lower endpoint to $y$. Reading any one of them raises that endpoint to $y$ and brings the width within $2\eps$.

On a binary table every member of $N$ is absent even from a minimizing support, so
\[
 l_N=L_g \qquad\text{and}\qquad u_N=\max_{x\in C\setminus N}g_x,
\]
which equals $y$ at zero tolerance.
\end{proof}
To see why $u_N$ matters, assign opposite corners of a binary cube grades $1/2$ and $1$, and all other cells zero. Removing the grade-one corner from the full cube leaves all pair views positive, so at $\eps=1/4$ the recorded table has $y=1/2$ and $N=\varnothing$. Since the same projections also allow both corners to be present or both to be absent, the score still ranges from zero to one and a certificate requires one read.

For the rest of this subsection we consider exact answers on binary tables. A descending scan using the initial floor attains~\eqref{eq:certificate} if it visits hits first within each grade. For $y>L_g$ with $r$ hits among $m$ entries of the winning grade, uniform tie breaking costs an expected excess of
\begin{equation}
 (m+1)/(r+1)-1=(m-r)/(r+1).
 \label{eq:headroom}
\end{equation}
The $m-r$ misses are exchangeable among the $r+1$ gaps around the hits, of which only the first incurs extra reads. At the floor the excess is zero regardless of order.
\begin{proposition}[A batch]\label{prop:certificate}
Let $y_g=Q_g(f)$ and
\[
 H_g=\{x\in C:g_x\ge y_g\}.
\]
A transcript on $f$ determines all scores if and only if $\bigcup_g N_g\subseteq Z$ and every $g$ with $y_g>L_g$ satisfies either $P\cap H_g\ne\varnothing$ or $W_i\setminus H_g\subseteq Z$ for some row $i$.
\end{proposition}
\begin{proof}
In~\eqref{eq:post}, the mandatory misses exclude precisely the entries that could raise an answer. For $y_g>L_g$ the lower endpoint reaches $y_g$ exactly when a hit belongs to $H_g$ or an entire surviving row lies there, giving the two alternatives.
\end{proof}
A miss required by one query can therefore certify another. The integer program in \appref{app:optimization} minimizes the union of reads, giving $C(f)=C_{\G,0}(f)$.

\subsection{Short evidence and a long search}
In Figure~\ref{fig:tree} the search has to discover which group to inspect. Increasing the number of groups makes this search arbitrarily expensive while the evidence stays short.
\begin{corollary}\label{cor:search}
In the middle case of Theorem~\ref{thm:switch}, for both binary and real tables,
\[
 \max_{f\in\F} |M_\eps(f)|=2m-1,\qquad
 \max_{f\in\F} C_{\G,\eps}(f)=2m,\qquad D_\eps=3m+h-3.
\]
For two rows, a certificate of size four always suffices while the search depth is $h+3$.
\end{corollary}
\begin{proof}
A unit pair entry certifies every score in its row, and at most one row lacks such an entry by the pair constraints. Only a score below $\gamma-2\eps\le\gamma/2$ can contribute to $M_\eps(f)$, which requires its own selector to be the row's sole unit entry. At most one query qualifies, contributing $m-1$ pair entries and $m$ data entries.

A unit data entry or two unit selectors in the exceptional row place every score there in $[\gamma/2,\gamma]$. With one unit pair entry per other row this costs at most $m+1$ reads. When the sole unit is a selector $s_{ia}$, we instead read this selector together with the pair entries and data group $a$. For query $(i,a)$ the largest known contribution $v$ then puts its score in $[v,\max(v,\gamma/2)]$, and the selector gives every other query on this row at least $\gamma/2$. These $2m$ replies also certify all other rows because each pair reply below one forces a unit at the other end.

To attain the bound, keep all entries at their caps except in row $i$, where the sole nonzero entry is $s_{ia}=1$. The $2m-1$ mandatory zeros would also be observed if we moved the unit to selector $b\ne a$, giving query $(i,b)$ score zero, or if we then added a unit in group $b$, giving it score $\gamma$. Since both completions are feasible and $\gamma>2\eps$, at least one additional reply is necessary.
\end{proof}
\section{The cost of finding a certificate}
\label{sec:graph}
We now isolate the gap between search depth and certificate length when each fiber carries a single query encoded by a conflict graph, proving NP-hardness and deriving an exact recursion. With one common query per row, the relation between search and evidence depends on which rows can return low scores together. To study this dependence on binary tables, retain the anchors and $k\ge1$ private labels per vertex of Theorem~\ref{thm:common}, introducing $s_{ij}$ only for edges of a simple graph $G$ on the $q$ queried indices. Removing a label leaves every retained label's neighbors in~\eqref{eq:common} unchanged. Write $d_i$ for the degree of vertex $i$ and $\alpha(G)$ for the independence number.

\subsection{Bounds from independent sets}
\begin{proposition}[The cost of compatible low scores]\label{prop:graph}
Let $B=\max_{f\in\F}|M_0(f)|$ be the largest number of mandatory misses on one table. For $0\le\eps<1/16$,
\begin{align}
 K_\eps &= 2|E(G)|+qk, \nonumber\\
 B &= \max_{S\ {\rm independent}}\sum_{i\in S}(k+d_i),\label{eq:graphB}\\
 B &\le D_\eps\le
 q+\max_{S\ {\rm independent}}\sum_{i\in S}(k+d_i-1)\le B+q-1 .\nonumber
\end{align}
In particular, $K_\eps/D_\eps\to q/\alpha(G)$ as $k\to\infty$ for fixed $G$.
\end{proposition}
\begin{proof}
Each vertex can score low in isolation, so its $k+d_i$ high-grade cells belong to the fixed plan. These sets are disjoint and contain all critical positions, giving $K_\eps$. By~\eqref{eq:incidence} the low vertices form an independent set. Conversely, for any independent $S$, set all high-grade cells at its vertices to zero and all remaining candidates to one. Every edge retains a hit, and each vertex outside $S$ has a private hit. Since the score gap exceeds $2\eps$, precisely the high-grade positions in low rows are mandatory misses, proving~\eqref{eq:graphB} and the lower bound.

While two unresolved vertices share an edge, probe one incidence and remove the vertex certified by its reply. Reaching an independent set $S$ costs $q-|S|$ probes, followed by at most $\sum_{i\in S}(k+d_i)$ to scan the remaining rows. At least one vertex survives, giving the last inequality. Since $\alpha(G)k\le B\le\alpha(G)k+2|E(G)|$, division by $k$ yields the limit.
\end{proof}
For example, the path and the star on four vertices both give $K_\eps=4k+6$, yet their maximum independent-set weights of $2k+3$ and $3k+3$ give limiting ratios of two and $4/3$, respectively.
\begin{corollary}[Hardness of computing depth]\label{cor:hardness}
For any fixed $0\le\eps<1/16$, both computing the optimal deterministic worst-case depth and computing $B$ are NP-hard even for disjoint common queries of one orientation on binary ternary tables.
\end{corollary}
The reduction in \appref{app:graphproofs} uses the number of private labels to recover $\alpha(G)$ from either cost.

\subsection{An exact recursion for the graph construction}
\label{sec:recursion}
The bounds in Proposition~\ref{prop:graph} leave a gap of up to $q-1$ probes. To determine which of these probes are necessary, we must keep track of entries that become unrestricted as their neighbors leave the search. In particular, a hit settles one endpoint of an edge while the opposite incidence may still contribute to its own row.

A useful first probe has two ways to make progress. A hit settles its own row and a miss settles its neighbor. A private entry offers only the first possibility. The recursion makes this advantage precise even when one of the rows has many more unread entries than the other.

Let $H$ be the remaining graph and let $m_i\ge d_H(i)$ count all unread high-grade entries at $i$. Each edge supplies two bits subject to~\eqref{eq:incidence}, leaving $m_i-d_H(i)$ free bits in row $i$. Write $V(H,m)$ for the optimal depth to compute each row's disjunction, with the empty disjunction equal to zero. The subscript $-i$ deletes coordinate $i$.
\begin{theorem}[An optimal first probe]\label{thm:recursion}
For $0\le\eps<1/16$ the graph construction has $D_\eps=V(G,(k+d_i)_i)$. If $H$ is edgeless, $V(H,m)=\sum_i m_i$. Otherwise
\begin{equation}\label{eq:recursion}
 V(H,m)=1+\min_{(i,j):\,\{i,j\}\in E(H)}
 \max\left\{V(H-i,m_{-i}),\ V(H-j,(m-e_i)_{-j})\right\},
\end{equation}
where $e_i$ is the unit vector at $i$ and the minimum ranges over both orientations of each edge. An optimal policy can therefore defer every free bit until the graph is edgeless.
\end{theorem}
On probing the incidence at $i$ of edge $\{i,j\}$, a hit removes $i$ and a miss removes $j$ while reducing the unread count at $i$ by one. The proof in \appref{app:graphproofs} shows why probing a free bit first cannot reduce the worst-case depth. Memoization uses at most $\prod_i(k+d_i+2)$ states because each vertex is absent or carries a count from zero to $k+d_i$.
\begin{corollary}[Stars and cliques]\label{cor:stars}
For $0\le\eps<1/16$, a star with $r\ge2$ leaves has $D_\eps=B=r(k+1)$ and a clique on $q$ vertices has $D_\eps=B+q-1$, attaining both extremes of Proposition~\ref{prop:graph}.
\end{corollary}
\begin{proof}
All $r$ leaves can score low together, forcing $r(k+1)$ misses. Probe the leaf incidence on each of the first $r-1$ edges until a miss settles the center. If $t$ hits precede this miss, completing the remaining leaves costs at most $t+(r-t)(k+1)$ overall, including the miss.

If all $r-1$ probes hit, inspect the center incidence on the last edge. A hit leaves $k+1$ positions in the last leaf for a total of at most $r+k+1$, while a miss settles that leaf and leaves $r+k-1$ positions in the center for a total of at most $2r+k-1$. Both totals are at most $r(k+1)$ for $k\ge1$ and $r\ge2$. On the clique, $B=k+q-1$ and Theorem~\ref{thm:common} gives the depth.
\end{proof}
\subsection{The length of the shortest evidence}
\label{sec:graphcert}
The excess of $D_\eps$ over $B$ on a clique could reflect the need for additional evidence of high scores. To isolate the cost of finding that evidence, fix a table with low rows $S$ and write $N[S]$ for $S$ together with its neighbors. The mandatory misses in $S$ certify every neighbor, leaving only the high scores outside $N[S]$ to explain.
\begin{theorem}[Graph certificates]\label{thm:graphcert}
For every compatible binary table in the graph construction,
\begin{equation}\label{eq:graphcert}
 C(f)=\sum_{i\in S}(k+d_i)+q-|N[S]|,\qquad \max_{f\in\F} C(f)=B.
\end{equation}
Thus the optimal worst-case search exceeds the largest minimum certificate by $q-1$ probes on a clique and attains it on a star with at least two leaves.
\end{theorem}
\noindent\textit{Proof idea.}\enspace The two terms in~\eqref{eq:graphcert} count different kinds of evidence. Every high-grade position in a low row must be read as a miss. These misses force hits in the neighboring rows, leaving exactly one further reply per vertex outside $N[S]$. The proof in \appref{app:technical} shows that even a probe outside the queried rows cannot cover two of these remaining vertices.

\begin{figure}[!ht]
\centering
\includegraphics[width=\linewidth]{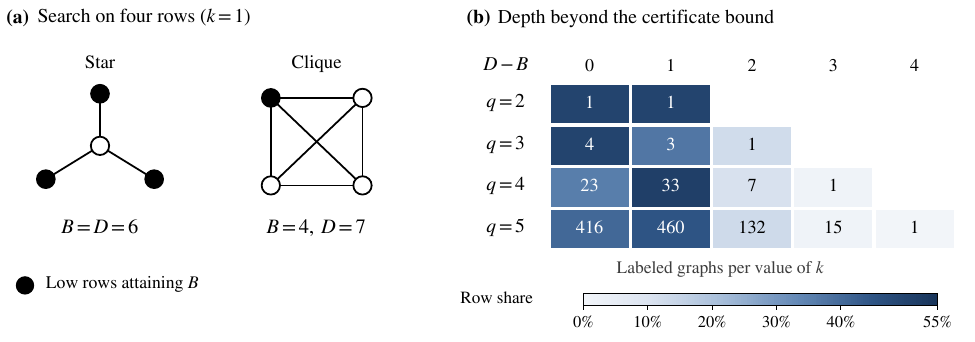}
\caption{Search depth and certificate size at zero tolerance. (a)~Star and clique instances on four vertices ($k=1$); filled vertices form a maximum-weight independent set attaining $B$. (b)~Distribution of the excess $D-B$ over all labeled graphs on $q\in\{2,3,4,5\}$ vertices (identical counts for $k=1$ and $k=2$), shaded by row share.}
\label{fig:graphs}
\end{figure}
We computed the difference $D-B$ for all 1,098 labeled graphs on two through five vertices at $k=1$ and $k=2$. Search required strictly more reads in 1,308 of the 2,196 cases. On five vertices, for each value of $k$, exactly 416 graphs attained $D=B$ and only the clique attained $D=B+4$ (Figure~\ref{fig:graphs}). We independently checked the recursion on 62 cases by allowing every unread bit as the first probe (\appref{app:optimization}).

\section{A lower bound from simultaneous misses}
\label{sec:packing}
To bound the worst-case adaptivity ratio $K/D$ on arbitrary binary pair-view archives without building a decision tree, we generalize the independent-set lower bound of Section~\ref{sec:graph} by maximizing the number of simultaneous mandatory misses—equivalently, finding the largest set of candidates that can be absent without leaving any observed pair without a witness.

For each grade $v>L_g$ occurring on $C$ under mask $g$, form the upper level set $A_{gv}=\{x\in C:g_x\ge v\}$. Write $\mathcal A$ for the distinct sets so obtained. Their union is the minimum fixed plan, and a union of any subfamily is \emph{admissible} if it contains no entire positive row.
\begin{theorem}[Simultaneous mandatory misses]\label{thm:packing}
Over binary tables compatible with the pair views,
\begin{equation}
 B=\max_{f\in\F}|M_0(f)|
  =\max_{\mathcal H\subseteq\mathcal A}
       \left\{\left|\bigcup_{A\in\mathcal H}A\right|:
       W_i\nsubseteq\bigcup_{A\in\mathcal H}A \text{ for every }i\right\}.
 \label{eq:packing}
\end{equation}
In particular, $B\le D\le K$, and $B=K$ precisely when one table attains every query minimum.
\end{theorem}
\begin{proof}
For each nonempty $N_g$, the smallest grade strictly above $Q_g(f)$ defines a level set equal to $N_g$. Their union $M_0(f)$ consists of absent entries and hence cannot exhaust a positive row.

Conversely, any admissible union $Z$ leaves a feasible support $C\setminus Z$. For each selected $A_{gv}$ this support scores strictly below $v$, making every entry of $A_{gv}$ mandatory. Since all absent candidates lie in $Z$, the mandatory set equals $Z$. Corollary~\ref{cor:union} gives the depth bounds. A union of size $K$ contains every critical entry, so its complementary support scores at most $L_g$ for every $g$ and feasibility forces equality. Conversely, a common minimizer forces the entire fixed plan.
\end{proof}
Even when $B<K$, search can cost $K$. For two point queries sharing a pair in a binary cube with all pairs present, at most one requested entry can be absent, so $B=1$. On the all-ones table either bit can be changed alone, giving $D=K=2$ by Corollary~\ref{cor:points}.

\minihead{Computing a bound from the index}
Choose each level set with a binary variable $a_A$ and denote membership in the union $Z$ by a binary variable $z_x$ for $x\in C$. To compute $B$, maximize $\sum_x z_x$ subject to
\begin{align}
 a_A&\le z_x &&(x\in A),\nonumber\\
 z_x&\le\sum_{A\ni x}a_A &&(x\in C),\label{eq:packingprogram}\\
 \sum_{x\in W_i}z_x&\le |W_i|-1 &&(\text{every positive row }i).\nonumber
\end{align}
The first two constraints identify $Z$ with the selected union and the last preserves a witness in every positive row. Each feasible integer solution therefore gives a lower bound on $D$. The relaxation to $[0,1]$ bounds $B$ from above and can fall below $D$, as in the two-point example.

For disjoint schemas the maximizing supports combine into a feasible archive, so the optima add. The same separation applies when we fix the archive and minimize the evidence required by Proposition~\ref{prop:certificate}.

\section{Verification costs on knowledge graphs and graded ratings}\label{sec:experiments}
We evaluate our bounds and Algorithm~\ref{alg:verify} on two hyper-relational knowledge graphs and one graded rating archive. Across both knowledge graphs, maintaining conditional score bounds after negative replies reduces tuple reads far more than changing the inspection order.

\subsection{Construction of the benchmark archives}
We assemble two binary ternary archives by pooling the three \wdname{} splits from StarE~\citep{StarE2020} and the two JF17K splits from HAHE~\citep{Wen2016,HAHE2023,JFnote}. Each pair of main relation and qualifier role defines a schema over deduplicated subject--object--qualifier triples.

For every observed pair across all three orientations, we retain both the maximum of the common grade~\eqref{eq:common} and the maximum of its complement along the same fiber. Because each fiber carries two queries, Theorem~\ref{thm:local} guarantees that nonadaptive cost is at most quadratic in adaptive depth on both archives. Each candidate tuple is charged once on its first inspection (hit or miss), and its reply is reused by all queries. Across ten random seeds ($0$--$9$), candidate tie-breaking priorities and query orderings are held fixed across all inference rules; logistic tie-breaking models are trained on the opposite archive and fall back to seeded priorities on ties.

\subsection{Residual uncertainty under pairwise projections}
We call a candidate \emph{ambiguous} if compatible tables disagree on its presence, and a query \emph{unresolved} if they disagree on its score. The gap between the two is sharpest on JF17K, where $41.61\%$ of candidates are ambiguous yet only $10.44\%$ of query scores remain unresolved (Table~\ref{tab:archives}): once projected views certify a high grade, residual uncertainty among lower grades cannot alter the max--min score.

\begin{table}[!ht]
\caption{Archive sizes and uncertainty under exact binary projections at zero tolerance. Percentages use the candidate and query totals in their respective groups. The last two columns count unresolved queries by individual worst-case budget.}
\label{tab:archives}
\centering\small
\setlength{\tabcolsep}{3pt}
\begin{tabular*}{\linewidth}{@{\extracolsep{\fill}}lrrrrrr@{}}
\toprule
& \multicolumn{2}{c}{Candidate records} & \multicolumn{2}{c}{Query scores} & \multicolumn{2}{c}{Unresolved only}\\[-1pt]
\cmidrule(lr){2-3}\cmidrule(lr){4-5}\cmidrule(l){6-7}
Archive & Total & Ambiguous & Total & Unresolved & $|T_g(0)|=1$ & $|T_g(0)|>8$\\
\midrule
\wdname & 48,568 & 7,072 (14.56\%) & 205,432 & 6,752 (3.29\%) & 5,291 & 64\\
JF17K & 60,978 & 25,370 (41.61\%) & 167,830 & 17,520 (10.44\%) & 9,463 & 709\\
\bottomrule
\end{tabular*}
\end{table}

\begin{figure}[!ht]
\centering
\includegraphics[width=\linewidth]{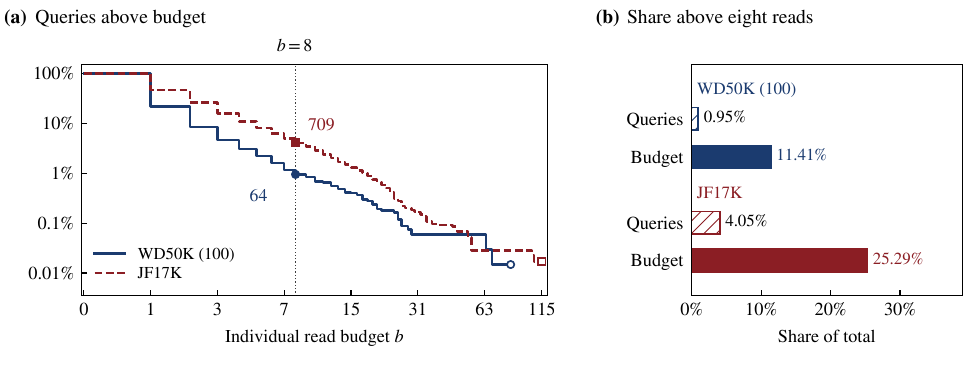}
\caption{Tail distribution of individual worst-case read budgets among unresolved queries at zero tolerance. (a)~Fraction of unresolved queries requiring more than $b$ reads on logarithmic axes (horizontal axis $\log_2(1+b)$); open markers indicate the final positive step. (b)~Share of unresolved queries with $|T_g(0)|>8$ versus their share of the cumulative individual budget.}
\label{fig:budgets}
\end{figure}

Among unresolved queries, a single read suffices for 5,291 instances on \wdname{} ($78.36\%$) and 9,463 on JF17K ($54.01\%$). At the upper tail (Figure~\ref{fig:budgets}), queries needing more than eight reads account for $11.41\%$ and $25.29\%$ of the cumulative individual budget, peaking at 83 and 115 reads. Sharing evidence across queries lowers the unified nonadaptive plan to 5,975 and 20,569 distinct reads, down from 10,304 and 43,553 when verifying each query in isolation.

\begin{figure}[!ht]
\centering
\includegraphics[width=\linewidth]{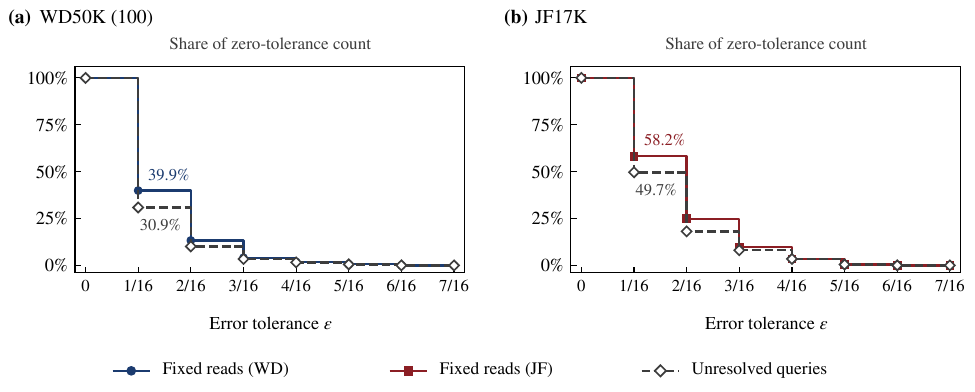}
\caption{Minimum fixed reads and unresolved queries as percentages of their zero-tolerance counts on (a)~\wdname{} and (b)~JF17K. Steps occur at multiples of $1/16$, reaching zero at $\eps=7/16$.}
\label{fig:tolerance}
\end{figure}

Raw query counts understate verification cost as tolerance increases (Figure~\ref{fig:tolerance}): at $\eps=1/16$, \wdname{} retains $30.9\%$ of its unresolved queries but $39.9\%$ of its fixed reads, and JF17K retains $49.7\%$ and $58.2\%$. Among the 2,086 and 8,699 active queries, 329 and 2,708 shed an entry at $L_g+1/8$, yet only 281 and 2,283 also carry a critical grade one step higher, showing that the gap condition~\eqref{eq:gap} often persists under perturbations of the critical set.

\subsection{Decomposition of read savings}
Table~\ref{tab:policies} separates the inspection schedule from the deduction rules applied after each reply: the cached baseline reuses direct replies with initial row constraints fixed; the focal update raises a row's minimum as low-grade candidates are ruled out; and the cross-row update records a forced hit whenever another row drops to a single surviving witness.

\begin{table}[!ht]
\caption{Distinct reads required to verify the entire workload. For online policies we give the mean and population standard deviation over ten matched orderings. The last two rows give the evidence cost when the recorded table is available to the optimizer.}
\label{tab:policies}
\centering\small
\setlength{\tabcolsep}{4pt}
\begin{tabular*}{\linewidth}{@{\extracolsep{\fill}}llrr@{}}
\toprule
Inspection order & Information used & \wdname & JF17K\\
\midrule
Fixed plan & Projections & 5,975 & 20,569\\
\midrule
Sequential & Cached replies & $5{,}269.2\pm10.1$ & $15{,}634.6\pm27.0$\\
 & Focal minimum & $4{,}635.1\pm19.9$ & $14{,}368.4\pm40.5$\\
 & Cross-row singleton & $4{,}826.0\pm18.1$ & $15{,}004.5\pm32.5$\\
 & Both updates & $4{,}261.1\pm14.8$ & $13{,}364.6\pm35.2$\\
 & Both with logistic ties & $4{,}267.5\pm15.2$ & $13{,}356.9\pm31.1$\\
\midrule
Greedy & Cached replies & $5{,}236.9\pm9.0$ & $15{,}418.3\pm34.4$\\
 & Focal minimum & $4{,}526.3\pm17.5$ & $13{,}946.7\pm34.8$\\
 & Cross-row singleton & $4{,}743.7\pm9.7$ & $14{,}825.3\pm29.7$\\
 & Both updates & $4{,}219.6\pm18.1$ & $13{,}079.9\pm24.0$\\
 & Both with logistic ties & $4{,}211.0\pm3.5$ & $13{,}034.5\pm5.1$\\
\midrule
Offline certificate & Direct hits required & 5,081 & 14,606\\
 & All valid evidence & 3,408 & 10,756\\
\bottomrule
\end{tabular*}
\end{table}

Under sequential scanning, focal-minimum updates alone save $12.03\%$ of reads on \wdname{} and $8.10\%$ on JF17K, while cross-row singleton propagation alone saves $8.41\%$ and $4.03\%$. Combining both rules saves $19.13\%$ and $14.52\%$ (987--1,027 fewer reads on \wdname{} and 2,208--2,312 on JF17K across all ten matched orderings). Propagating all singletons—including on the focal row—still takes 4,340.1 and 13,630.4 reads on average, because a row minimum can rise while multiple witnesses remain.

\begin{figure}[!ht]
\centering
\includegraphics[width=\linewidth]{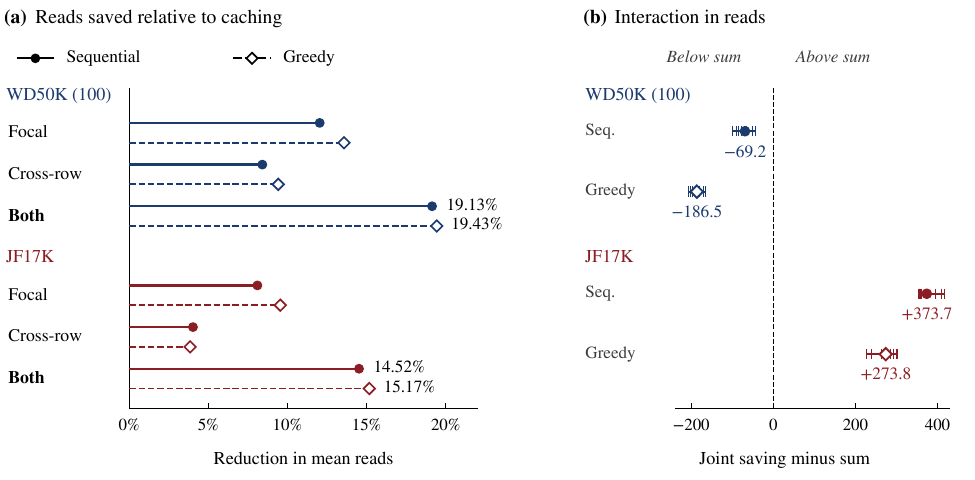}
\caption{Ablation of conditional bound updates. (a)~Mean read reduction relative to the corresponding cached baseline under sequential and greedy scheduling. (b)~Interaction between focal and cross-row updates, measured as joint saving minus the sum of individual savings across ten paired orderings (ticks) and their arithmetic mean (symbols).}
\label{fig:interaction}
\end{figure}

Denoting by $n_0,n_f,n_c,n_{fc}$ the read counts under caching alone, each rule separately, and both rules together, the interaction $(n_f-n_{fc})-(n_0-n_c)$ measures how focal updates shift the marginal gain of cross-row inference. Because each deduction changes which tuples are probed next, even the sign of this interaction is archive-dependent (Figure~\ref{fig:interaction}): under sequential scanning it averages $-69.2$ reads on \wdname{} (cross-row savings drop from 443.2 to 374.0) versus $+373.7$ on JF17K (rising from 630.1 to 1,003.8), with the same signs across all ten orderings and under greedy scheduling. Across the 30 and 54 schemas with unresolved queries on \wdname{} and JF17K, 17 and 32 schemas achieve net read reductions, with median per-schema savings of $2.57\%$ and $7.32\%$.

\paragraph{Choosing the next read}
Probe ordering has a much smaller effect than bound updates. Greedy scheduling saves only $0.61\%$ and $1.38\%$ over sequential scanning under caching alone, and $0.97\%$ and $2.13\%$ once both updates are active; adding logistic tie breaking contributes only $0.20\%$ and $0.35\%$ more. Equation~\eqref{eq:headroom} explains this narrow headroom: when queries are treated individually, at most 641 queries on \wdname{} and 3,720 on JF17K can benefit from better tie resolution.

\paragraph{Comparison with minimum certificates and worst-case bounds}
On the recorded tables, the strongest online policy uses 803.0 and 2,278.5 reads above the offline minimum certificates; requiring a direct hit for every answer above its floor costs even more than the updated sequential scan because it forfeits the deductive force of misses. In the worst case over all compatible archives, the integer program~\eqref{eq:packingprogram} gives $B=3{,}513$ on \wdname{} and $12{,}489\le B\le13{,}326$ on JF17K. Combined with the fixed plans (writing $D_{\rm WD}$ and $D_{\rm JF}$ for the optimal adaptive depths on \wdname{} and JF17K), this yields
\[
 3{,}513\le D_{\rm WD}\le5{,}975,\qquad
 12{,}489\le D_{\rm JF}\le20{,}569 ,
\]
bounding the worst-case adaptivity ratio $K/D$ by at most $1.71$ on \wdname{} and $1.65$ on JF17K.

\subsection{Break-even latency under serial retrieval}\label{sec:timing}
With replies stored in a NumPy array, maintaining conditional bounds increases mean in-memory scan time from 20.7 to 27.6~ms on \wdname{} and from 66.4 to 95.2~ms on JF17K. Under serial external retrieval with latency $\tau$ per read, letting $t_0$ and $t_{fc}$ denote the in-memory times of the cached and updated scans, the net time saved by updating is
\begin{equation}\label{eq:delay}
 S(\tau)=(n_0-n_{fc})\tau-(t_{fc}-t_0).
\end{equation}
Dividing the added compute by the 1,008.1 and 2,270.0 avoided reads gives break-even latencies of $6.8$ and $12.7$~\textmu s. A repeated measurement on the same host and a third run on an Apple~M3 reproduced identical read counts with lower update overhead, shifting the break-even thresholds to $3.9$/$7.9$~\textmu s and $3.7$/$7.6$~\textmu s respectively (Supplementary Table~S2 and \appref{app:timing}).

\begin{figure}[!ht]
\centering
\includegraphics[width=\linewidth]{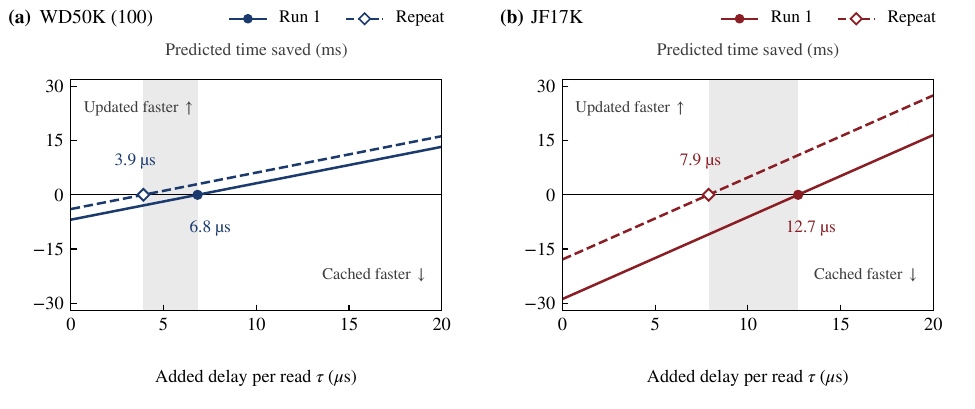}
\caption{Predicted net time saved $S(\tau)$ under serial retrieval as a function of external read latency $\tau$ on (a)~\wdname{} and (b)~JF17K for the two archived timing runs. The shaded band spans the break-even interval between runs; Supplementary Table~S2 reports the third run on an Apple~M3.}
\label{fig:time}
\end{figure}

At $\tau=20~\mu\text{s}$ per read, all three timing runs favor the updated scan, saving $13.3$--$16.5$~ms on \wdname{} and $16.6$--$28.1$~ms on JF17K; at $\tau=10~\mu\text{s}$, updating remains faster across every run on \wdname{} while straddling the break-even threshold on JF17K (Figure~\ref{fig:time}).

\subsection{Graded relations and interval projections}
\begin{figure}[!ht]
\centering
\includegraphics[width=\linewidth]{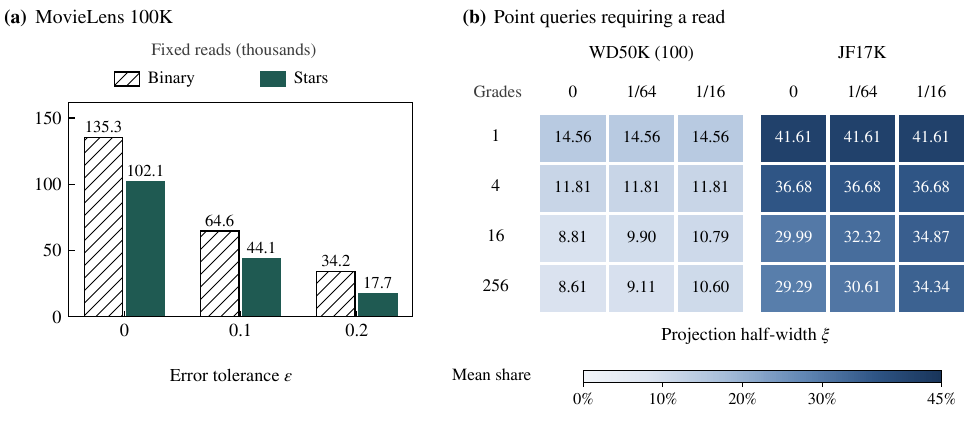}
\caption{Graded relations and interval projections. (a)~Minimum fixed reads on daily MovieLens 100K under binary and star-rated encodings across tolerances $\eps\in\{0,0.1,0.2\}$. (b)~Mean percentage of candidate point queries requiring inspection at $\eps=1/16$ over ten synthetic grade assignments with $M$ grade levels and projection half-width $\xi$.}
\label{fig:grades}
\end{figure}

In MovieLens 100K~\citep{Harper2015}, each user--movie--day triple carries a membership grade equal to its star rating divided by five, and each user--movie query combines that grade with recency (the fraction of the observation span elapsed by that day). Across 100,000 pairs, exact daily projections leave 28,249 scores unresolved with a fixed budget of 102,063 reads, dropping at tolerances $0.1$ and $0.2$ to 14,045 and 7,136 unresolved queries (44,116 and 17,712 fixed reads). Collapsing all recorded grades to unity raises these three fixed budgets to 135,280, 64,565, and 34,209, so retaining star ratings cuts fixed budgets by $24.55\%$, $31.67\%$, and $48.22\%$ (Figure~\ref{fig:grades}a): a two-star rating caps even the most recent date at $0.4$, making many candidate dates indistinguishable.

On the recorded graded table, the descending scan uses 90,374, 40,119, and 16,478 reads at the three tolerances (11,689 below the fixed budget at $\eps=0$). By Theorem~\ref{thm:single}, this instance-level saving coexists with worst-case optimality of the fixed order: an early high contribution can settle a query on the recorded table, whereas a minimizing compatible table forces inspecting the entire critical set.

Adding a functional constraint narrows the range further: if each user rates a movie at most once, the user--movie projection discloses that rating, leaving only date ambiguity and cutting ambiguous daily scores to between 11,879 and 16,242 (\appref{app:movie}).

Finally, holding the knowledge-graph triples fixed while varying grade resolution and projection interval half-width $\xi$, exact projections with 16 equally spaced grades at $\eps=1/16$ require inspecting $8.81\%$ of candidate point queries on \wdname{} and $29.99\%$ on JF17K, rising to $10.79\%$ and $34.87\%$ at $\xi=1/16$. With four grades, both shares remain constant because the grade spacing $1/4$ exceeds the total interval width $1/8$, preventing adjacent levels from witnessing a maximum, whereas at 16 grades adjacent levels become eligible and release previously forced entries (Figure~\ref{fig:grades}b and \appref{app:noise}).

\section{Discussion}\label{sec:discussion}
\paragraph{Deduction versus learned probe ordering}
A central practical lesson of our empirical study is that maintaining exact structural deductions after misses matters far more than refining the order of inspection. Under pairwise projections, candidate ties at the winning grade are typically narrow, leaving limited headroom for greedy or learned tie breaking. By contrast, focal-row minimum updates and cross-row singleton propagation directly shrink the feasible set of tables after every miss. Learned ranking models are therefore most likely to pay off only in workloads where winning-grade tie groups are unusually large and dominated by misses, rather than as a substitute for exact conditional bound maintenance.

\paragraph{Deployment regimes and representation choices}
Whether conditional bound maintenance is net faster in wall-clock time depends on the retrieval medium. When the underlying relation resides entirely in RAM, the extra bookkeeping can exceed the saved array lookups; once tuple verification crosses an SSD, network, or external API boundary with microsecond-or-higher serial latency, the compute overhead becomes negligible relative to avoided reads. Similarly, retaining graded membership values rather than binarizing projections pays off whenever low-to-moderate grades cap downstream max--min scores and collapse candidate ambiguity before probing begins.

\paragraph{Structural boundaries and limitations}
Our worst-case guarantees rely on two structural assumptions whose relaxation alters verification complexity. First, as shown in \appref{sec:operators} and \appref{app:movie}, adding global cardinality constraints or functional keys (such as requiring at most one rating per user--movie pair) prevents raising an unread entry in isolation, invalidating the single-query lower bound and shrinking ambiguity further. Second, our model charges probes sequentially one tuple at a time; under batched or parallel retrieval, round complexity replaces sequential probe count as the primary bottleneck. Finally, while single-query optimality extends cleanly to arbitrary continuous monotone coordinate maps (\appref{sec:operators}), whether batch local queries under non-max--min operators such as max--product exhibit an equally sharp preference-scale dichotomy remains open.

\section{Conclusions}\label{sec:conclusion}
Cross-fiber coupling induced by shared pairwise projections fundamentally separates interactive verification of max--min fuzzy queries from both static fuzzy relation equations and independent-interval uncertainty. Whenever a negative probe eliminates all but one witness on a shared pair, that miss acquires deductive force across disjoint fibers—yielding no worst-case adaptive gain on isolated or point queries, yet governing a sharp transitivity phase transition on local batches, separating short certificates from deep online search, and enabling lightweight online verification on real knowledge graphs.

Future work naturally follows three directions: characterizing round-optimal verification under parallel or batched tuple probes, incorporating functional keys and higher-arity projection overlaps into the complexity model, and identifying the exact class of monotone aggregation operators beyond max--min that exhibit a sharp preference-scale dichotomy.

\section*{CRediT authorship contribution statement}
\textbf{Ruiqi Liu} contributed to the investigation and wrote the original draft.
\textbf{Yanlan Kang} and \textbf{William Cheng-Chung Chu} supervised the research and reviewed and edited the manuscript.

\section*{Funding}
This research received no specific grant from any funding agency in the public, commercial or not-for-profit sectors.

\section*{Declaration of competing interest}
The authors declare that they have no known competing financial interests or personal relationships that could have influenced the work reported in this paper.

\section*{Data availability}
The replication code and derived results are available on \href{https://github.com/rachael1216/adaptive-fuzzy-verification/tree/v1.0.0}{GitHub, version 1.0.0}~\citep{Liu2026software}. The release includes both timing files used in Figure~\ref{fig:time}. The journal supplement adds the plotting scripts, Tables S1--S4 and the raw timings and summary code for the M3 check. The original records are distributed separately by \href{https://github.com/migalkin/StarE/tree/master/data/clean/wd50k_100/statements}{StarE} for WD50K (100)~\citep{StarE2020}, \href{https://github.com/LHRLAB/HAHE/tree/main/data/jf17k}{HAHE} for JF17K~\citep{Wen2016,HAHE2023} and \href{https://grouplens.org/datasets/movielens/100k/}{GroupLens} for MovieLens 100K~\citep{Harper2015}. The script \texttt{fetch.py} lists the six source files and verifies their SHA-256 digests. Redistribution of MovieLens 100K is governed by the \href{https://files.grouplens.org/datasets/movielens/ml-100k/README}{GroupLens license}.

\section*{Declaration of generative AI and AI-assisted technologies in the writing process}
During the preparation of this work, the authors used AI-assisted tools for language editing, typesetting, and plotting code. After using these tools, the authors reviewed and edited the content as needed and take full responsibility for the content of the publication.

\bibliographystyle{compling}
\bibliography{references}
\clearpage

\appendix

\section{Two proofs for the graph construction}
\label{app:graphproofs}
\begin{proof}[Proof of Corollary~\ref{cor:hardness}]
Fix $0\le\eps<1/16$ and choose $k=2|E(G)|+1$. Once we have read both incidences of every edge, the rows with no positive incidence form an independent set by~\eqref{eq:incidence}. Reading their private entries costs at most $\alpha(G)k$ further probes, so~\eqref{eq:graphB} gives
\[
 \alpha(G)k\le B\le D_\eps\le 2|E(G)|+\alpha(G)k<(\alpha(G)+1)k .
\]
We can therefore recover $\alpha(G)$ from either $B$ or $D_\eps$ by dividing by $k$ and rounding down. The construction uses only $2(q+1)+4|E(G)|+4qk$ candidate cells, and computing $\alpha(G)$ is NP-hard since it gives the clique number of the complement \citep{Karp1972}.
\end{proof}

\begin{proof}[Proof of Theorem~\ref{thm:recursion}]
Since the grades differ by more than $2\eps$, estimating every score requires deciding the disjunction in each row. Every assignment to the row bits satisfying~\eqref{eq:incidence} extends to a feasible table with all other candidate entries set to one. On this family any probe outside the rows has a known reply, while the row bits alone determine the scores on every feasible table. The two problems thus have the same depth.

With no edges, the all-zero input forces a read of every bit. Otherwise consider probing the incidence at $i$ on $\{i,j\}$. A one settles $i$ and leaves the opposite bit free at $j$, whereas a zero settles $j$ and reduces the count at $i$ by one. In either branch we can set all untouched bits of the deleted row to one, so every assignment satisfying the surviving edges extends to that branch. This gives the two residual problems in~\eqref{eq:recursion}.

To see why a free bit can wait, observe that adding one such bit increases optimal depth by at most one. We can run the original policy and inspect the extra bit only if its row would otherwise score low. Now induct on $\sum_i m_i$ for graphs with at least one edge. A policy starting with a free bit in row $w$ pays at least $1+V(H,m-e_w)$ on the zero branch. By induction an optimal policy for this smaller problem starts with an oriented edge. If we probe the same incidence in the original problem, each residual state gains at most one free bit, and none if $w$ leaves the graph. The resulting depth is at most $1+V(H,m-e_w)$, so an edge can always go first. When no free bits remain this is automatic, which supplies the base case.
\end{proof}

\section{Queries spanning several blocks}
\label{app:address}
Even a monotone Boolean expression with many relevant variables can have logarithmic query depth \citep[Theorem~3.5]{Amarilli2022}. We realize this behavior with pair views and determine both costs exactly.
\begin{theorem}[Unrestricted masks]\label{thm:address}
For each integer $d\ge1$ there are exact pair views of a binary ternary table and $2^d$ binary query masks with minimum fixed cost $2^d+2d$ and minimum adaptive depth $2d+1$ for every $0\le\eps<1/2$.
\end{theorem}
\begin{proof}
Give each of $d+2^d$ disjoint $2\times2\times2$ blocks its own values for each role, with pair maxima one within blocks and zero between blocks. In each block $j\le d$ mark two selectors $s_{j0},s_{j1}$ sharing a pair, so $\max(s_{j0},s_{j1})=1$. In each remaining block mark one data entry $z_a$, indexed by $a\in\{0,1\}^d$. Every other within-block pair has an unmarked completion, so filling the unmarked entries in these blocks with ones extends any assignment satisfying the selector constraints.

Query $a$ takes the maximum of $z_a$ and the $d$ selectors $s_{j,1-a_j}$. It scores zero when $z_a=0$ and the sole one in each selector pair is at index $a_j$. Since each selected entry can then rise to one on its own, a fixed plan needs every marked entry. Reading all selectors first leaves at most one query unresolved, as avoiding every positive selector fixes each bit of $a$. Its data entry then determines the answer.

For a matching lower bound, answer the first distinct probe in each selector pair with one and the second with zero, repeating earlier replies on revisits. Return zero on data entries and between blocks, and one on all other entries. Complete each selector pair with exactly one positive entry, choosing either order for untouched pairs, and set all unread data to zero. If $a_j$ indexes the one in pair $j$, then $Q_a=0$. If any zero selector or $z_a$ were unread, raising it to one would change the answer without changing the replies. Thus the policy must read $z_a$ and all $d$ zero selectors, each of which requires an earlier probe of its mate.
\end{proof}

\section{Randomized algorithms with a failure budget}\label{app:random}
In the randomized decision-tree framework \citep{Yao1977,SaksWigderson1986,Buhrman2002}, consider the local queries of Section~\ref{sec:local} and suppose a randomized algorithm returns the exact score vector with probability at least $1-\eta$ on every input, where $0\le\eta<1/2$. Write $R$ for its worst-case expected number of reads and set $u=R/(1-2\eta)$.

\begin{corollary}\label{cor:random}
The deterministic fixed cost satisfies
\[
 K\le\rho u^2\min\{h,u+1\},
\]
and for exact binary pair views,
\[
 K\le\rho u^2\min\{h,2\}.
\]
\end{corollary}
\begin{proof}
Run the algorithm on two inputs with different answers using the same random tape. Both runs succeed with probability at least $1-2\eta$, and on that event they must probe a position where the inputs differ, since their histories agree until then.

For each active fiber, compare $c$ with a table that minimizes one unresolved score and agrees with $c$ outside the fiber. The run on $c$ must visit each such fiber with probability at least $1-2\eta$. Summing over fibers gives at most $\rho u$ active fibers because each read visits at most $\rho$ of them. Likewise, on a table minimizing several scores together, compare the table in turn with each alternative obtained by raising one critical position to its cap. Each position in the critical union is read with probability at least $1-2\eta$, so the union has size at most $u$.

To find common minimizers on a fiber, first try the lower vector $\lambda$ in~\eqref{eq:box}, which minimizes every score if feasible. Otherwise choose $\lfloor u\rfloor+1$ eligible witnesses, or all if fewer exist. Raising $\lambda_w$ alone to $\ell_B$ gives a table $\lambda^w$ that fails to minimize $g$ only if $\min(g_w,\ell_B)>L_g$. Such a $w$ belongs to $T_g(0)$, which has at most $\lfloor u\rfloor$ members. If fewer witnesses exist, taking them all still supplies a minimizer for each score because every feasible table dominates some $\lambda^w$. Grouping masks by such a witness gives at most $\min\{h,\lfloor u\rfloor+1\}$ groups per fiber.

For exact binary views, Lemma~\ref{lem:shared} supplies a single input forcing any proper critical union by individual changes of entries. The same probability argument bounds its size by $u$. If the union covers $W_B$, split an inclusion-minimal cover into two nonempty parts as in Theorem~\ref{thm:local}. Each part has a proper union, giving the factor $\min\{h,2\}$. Summing the respective bounds over the active fibers proves both claims.
\end{proof}

The constructions of Theorems~\ref{thm:common} and~\ref{thm:graded} thus give matching exponents for every fixed failure probability $\eta<1/2$. The tolerance $\eps$ in Theorem~\ref{thm:single} instead measures numerical error.

\section{Extension to monotone maps and a counterexample}
\label{sec:operators}
Max-separable objectives arise in latticized optimization \citep{LiFang2009}. To extend the probing argument to these objectives, we need the least value at which an entry can witness a row and the largest contribution that entry can make.
\begin{proposition}[Monotone coordinate maps]\label{prop:operators}
Let $\phi_{ix}$ and $\psi_x$ be continuous nondecreasing maps from $[0,1]$ to itself, all vanishing at zero. Given $\ell_i\le\max_x\phi_{ix}(f_x)\le h_i$, consider the score $S(f)=\max_x\psi_x(f_x)$ and define
\begin{align*}
 c_x&=\min_i\max\{u\in[0,1]:\phi_{ix}(u)\le h_i\},\\
 W_i&=\{x:\phi_{ix}(c_x)\ge\ell_i\},\\
 \beta_{ix}&=\min\{u\in[0,c_x]:\phi_{ix}(u)\ge\ell_i\}\quad(x\in W_i).
\end{align*}
The system is feasible exactly when every positive row has a nonempty $W_i$. In that case the attainable scores form $[L,U]$, where
\[
 L=\max_{i:\ell_i>0}\min_{x\in W_i}\psi_x(\beta_{ix}),\qquad
 t_x=\psi_x(c_x),\qquad U=\max_x t_x.
\]
The single-query risk formula and the fixed union rule hold with these substitutions.
\end{proposition}
\begin{proof}
Each preimage $\phi_{ix}^{-1}([0,h_i])$ is a closed initial interval containing zero, so intersecting these intervals gives precisely $[0,c_x]$. The cap vector therefore witnesses every positive row that any feasible table could witness, and continuity ensures that each eligible entry attains its threshold.

Any witness for row $i$ contributes at least $\min_{x\in W_i}\psi_x(\beta_{ix})$. Choose a minimizing witness for each positive row and give each entry the largest threshold assigned to it, or zero if unused. By monotonicity even a shared entry contributes at most $L$, so this table attains the lower bound, including $L=0$ when there are no positive rows. The segment from this table to $c$ stays feasible, and continuity gives every intermediate score.

Sorting the $t_x$ and tracking the largest observed $\psi_x(f_x)$ gives the upper bound of Theorem~\ref{thm:single}. On the minimizing table, raising an unread entry to its cap preserves feasibility and realizes $t_x$ without changing any reply. This gives the matching lower bound and forces every member of the fixed union.
\end{proof}

For max--product observations $\phi_{ix}(u)=a_{ix}u$, a positive coefficient imposes the cap $\min(1,h_i/a_{ix})$ and, when eligible, the threshold $\ell_i/a_{ix}$. Because a zero coefficient contributes nothing to a positive row, we need consider only positive coefficients when selecting witnesses. For $\psi_x(u)=g_xu$ the outer maximum bounds the score one entry at a time, so we order the entries by the products $g_xc_x$.

\minihead{Failure of the lower bound under cardinality constraints}
Suppose every pair in a binary $2\times2\times2$ cube is present and we also know that the cube contains exactly four ones. The four parallel lines in each direction partition the cube, so each has exactly one hit. Adjacent bits must alternate, leaving only the even and odd parity tables. A mask selecting $000$ and $011$ scores one on the even table and zero on the odd table. Both entries would be critical under~\eqref{eq:T}, yet reading $000$ determines the parity and hence the score. The count rules out raising either entry alone, much as a database key restricts the completions in~\appref{app:movie}.

\section{Computation of certificates and bounds}
\label{app:optimization}

\minihead{Sparse observations}
Two passes over the nonzero mask entries suffice to compute $c$ and then build the positive witness sets, detecting infeasibility in $O(n+r+\sum_i|\supp(a_i)|)$ operations. For a dense query we can compute $L_g$ and select one order statistic in linear time in this representation. Sorting the contributions for the full risk curve takes a further $O(n\log n)$ operations. These costs assume an explicit candidate domain. For a ternary table with projections $P_{12},P_{13},P_{23}$ we enumerate
\[
 \bigcup_{(a,b)\in P_{12}}\{(a,b,v):v\in N_{13}(a)\cap N_{23}(b)\},
\]
where each neighborhood lists third-role values in the indicated projection. Missing pairs have maximum zero, while complete pair views on three roles of size $p$ yield $p^3$ candidates.

If $s$ is the largest contribution observed on the probed set $R$, with $s=0$ for an empty set, the cached scan retains
\[
 [\max\{L_g,s\},\ \max\{s,\max_{x\notin R}t_{gx}\}].
\]
Conditioning can raise the lower endpoint when a miss eliminates a possible witness.

\minihead{Computing the smallest certificate}
The offline optimizer knows the archive and uses binary variables $p_x$ to indicate reads. For each $g$ with $y_g>L_g$, let $\mathcal A_g$ contain the singleton $\{x\}$ for each recorded $x\in H_g$ and the set $B\setminus H_g$ for each observed pair whose candidate fiber $B$ contains only misses outside $H_g$. Every such fiber has a hit in $H_g$, so we need only enumerate fibers incident to these hits. With one binary variable $z_A$ per distinct set of reads, we solve
\begin{align}
 \min\quad &\sum_x p_x \nonumber\\
 \text{subject to}\quad
 &p_x=1 &&(x\in M_0(f)),\nonumber\\
 &z_A\le p_x &&(A\in\textstyle\bigcup_g\mathcal A_g,\ x\in A),\nonumber\\
 &\sum_{A\in\mathcal A_g}z_A\ge1 &&(g:\ y_g>L_g). \label{eq:milp}
\end{align}
By Proposition~\ref{prop:certificate}, every feasible selection certifies the scores, and every certificate gives a feasible solution by setting $z_A=1$ exactly when all of $A$ was read. The optimum is therefore $\Cert(f)$. Allowing only recorded hits as alternatives gives the direct-hit comparison in Table~\ref{tab:policies}.

Before solving, we remove mandatory entries from each set, drop constraints with an empty alternative, merge duplicates and use $p_x$ directly for singletons. With the requested relative gap set to zero, SciPy's \texttt{milp} interface to HiGHS reported matching integer objectives and dual bounds for both programs on both archives. We check the returned certificates by recomputing all scores after removing inspected zeros from pair rows and adding inspected hits as singleton rows. Exhaustive checks on small instances independently test the reduction.

\minihead{Constructing tables with many mandatory misses}
We solved the integer program~\eqref{eq:packingprogram} for all 30 active schemas on \wdname{} and the 47 on JF17K with at most 750 critical candidates. To limit solver time on the seven larger schemas we used the continuous relaxation for upper bounds and constructed feasible unions for lower bounds. Starting from the empty union, we added each distinct upper level set if every row would retain a candidate. We kept the largest union obtained in increasing and decreasing order of size and twenty shuffled orders (seeds 0--19).

For each constructed union, setting its complement to one yields a feasible binary archive whose mandatory misses directly witness the reported lower bounds.

\minihead{Graph checks}
We checked the independence-number bounds and evaluated~\eqref{eq:recursion} at $k=1,2$ for every labeled graph on two to five vertices (2,196 instances). On 62 instances a separate search over assignments and probes, including free bits, gave identical depths. The supplement lists these graphs and the checks on stars.

\section{Experimental protocol}\label{app:ranking}
\subsection{Archive construction and ranking}
The StarE training, validation and test files contain 31,314 statements, while 46,320 of the 100,947 JF17K statements in the HAHE training and test files contain additional roles. We emit a triple for every occurrence of a qualifier value, including repetitions, before deduplicating within each schema. On \wdname{} the 45,472 emitted triples yield 45,184 distinct records across 580 schemas, whose pairwise join adds 3,384 candidates. On JF17K the corresponding 60,400 triples yield 50,813 records across 179 schemas and a further 10,165 candidates.

To measure the scope for better ordering, we scan each query separately in descending grade until we obtain a hit or exhaust the entries above the initial floor. Within a group of equal priorities,~\eqref{eq:headroom} gives the expected cost when a hit is present, while a group containing only misses costs its full size. Summing through the first group containing a hit gives the isolated costs in Supplementary Table~S1.

The ranking models use 13 features obtained by taking natural logarithms of the three fiber sizes, the six directional degrees of the role values, the three pair projection sizes and the candidate count in the schema. We sort each group of counts before fitting the models on ambiguous candidates from the other archive. The multiplicity rule ranks by the product of the fiber sizes, with smaller products first. Logistic regression uses $C=1$ and at most 1,000 iterations, while histogram gradient boosting uses 100 rounds, at most 15 leaves, learning rate $0.08$, unit $L_2$ penalty and seed 17 with early stopping disabled.

Relative to random tie breaking, logistic ranking saves $0.29\%$ and $2.22\%$ on the two archives, compared with $6.19\%$ and $12.41\%$ for an oracle that places a hit first whenever possible. Using unrounded costs, logistic ranking recovers $4.67\%$ and $17.89\%$ of the attainable saving. On JF17K, boosting yields a higher support AUROC than logistic regression ($0.767$ versus $0.757$) yet requires more reads because only the order within a tied grade of a particular query affects its inspection cost.

\subsection{Timing protocol}\label{app:timing}
The two archived runs in Figure~\ref{fig:time} used CPython 3.12.12 on the same Arm Mac. We also ran the released benchmark on an Apple M3 with 8~GB of memory, macOS 15.7.9 and CPython 3.12.12. In each run, a NumPy array supplied replies. We timed priority generation, initialization, probes and updates, excluding construction of the join and masks and subsequent answer validation. After a warm-up we rotated the four policies over four repetitions for each of ten seeds. We report the mean of the ten within-seed medians.

The repeat used the unpacked distribution. Both archived runs retained the shared routine that builds the set of affected queries even for sequential scans, which leave it unused. All three runs matched on reads and execution order for each of 320 trials. Between the first run and the repeat, the incremental update overhead decreased from $6.891$ to $3.946$~ms on \wdname{} and from $28.847$ to $17.890$~ms on JF17K, shifting the predicted break-even thresholds accordingly (Supplementary Table~S2). The first run gave cached and updated greedy times of 50.6 and 76.7 ms on \wdname{} and 195.7 and 310.2 ms on JF17K.

\subsection{Time bins and a user--movie key}\label{app:movie}
We read the four fields of the MovieLens 100K ratings file, numbering UTC days or months from the first observed bin through the last. With $T$ bins, a rating of $s$ stars in bin $t$ contributes $\min(s/5,t/T)$, which we evaluate in integer units of $1/(5T)$. In the binary control every recorded entry receives five stars. The scan examines entries in descending order of $t_{gx}$, preferring later times in ties, and returns the midpoint once the remaining width is at most $2\eps$. Each query begins with the public views alone. Since the queried fibers are disjoint, their individual fixed budgets add to the fixed union in Supplementary Table~S3.

With the key disclosed, a user--movie maximum $p_{um}$ fixes the unique rating, leaving only dates $t$ whose user--date maximum $p_{ut}$ and movie--date maximum $p_{mt}$ satisfy $p_{ut}\ge p_{um}$ and $p_{mt}\ge p_{um}$. Whenever a user--date or movie--date maximum has only one possible witness of the required grade, we fix that assignment, remove its alternative dates and repeat until the domains stabilize. Every feasible assignment survives, so counting pairs with at least two remaining scores gives an upper bound on ambiguity. For a lower bound we move a rating to a surviving date with a different score whenever both original date maxima retain another witness. Each move gives a separate feasible alternative to the recorded table, which suffices to establish ambiguity for that pair.

\subsection{Varying the precision of the projections}\label{app:noise}
For each recorded knowledge graph triple we draw $u_x$ independently and uniformly on $[0,1)$ and assign $f_x=(1+\lfloor Mu_x\rfloor)/M$, keeping unrecorded entries at zero. We reuse the draws across resolutions $M$ for each of ten seeds. For a positive maximum $p_i$ we report $[p_i-\xi,p_i+\xi]\cap[0,1]$, keeping zero maxima fixed. Here $\xi$ controls the width of an interval known to contain the observation.

For a point query on $x$, the largest $\ell_i$ among rows with $W_i=\{x\}$ gives the lower endpoint, with zero as the default. We check that each recorded grade lies between this endpoint and $c_x$. At tolerance $1/16$ the entry needs inspection precisely when the interval width exceeds $1/8$ (Supplementary Table~S4). Even a small change can alter the set of witnesses. Under $\max(f_1,f_2)=1$, knowing $f_2=1$ leaves $f_1$ unrestricted, whereas knowing $f_2=1-\xi$ for any $0<\xi<1$ forces $f_1=1$.

\section{Finite checks and reproduction}\label{app:checks}
We evaluate finite decision trees by grouping the remaining tables according to each possible reply. Whenever a score range exceeds $2\eps$, we minimize one plus the largest residual depth over probes that split the current set, caching the result for each set encountered. The recursion returns zero once all score ranges fit the tolerance.

\paragraph{Ranges and local costs}
The 166 classes of binary cubes under equality of pair views and the 256 binary masks give 42,496 endpoint comparisons. The 165 classes with nonempty support yield 42,240 point workloads. Among 1,500 four-cell interval systems on a three-grade grid, 123 were infeasible and the others yielded 6,885 budget comparisons. For local queries we grouped all binary $2\times2\times3$ and three-grade $2\times2\times2$ tables by exact fiber maxima and sampled masks with seed 341. The resulting 1,168 binary and 2,184 graded workloads satisfied the depth bounds and the sufficiency and elementwise necessity of the fixed union. Exhaustive search on 567 further binary workloads with seed 83 matched the optimized certificate sizes.

\paragraph{Selectors and accuracy}
For Theorem~\ref{thm:graded}, the 6,912 inputs with two rows, two selectors and entries at zero or their caps gave depth six. With the background fixed at its caps in Theorem~\ref{thm:switch}, 12,160 of the $2^{14}$ assignments at $m=h=2$ and $\gamma=1$ were feasible. At errors $0,1/4,1/2$ the computed pairs $(K_\eps,D_\eps)$ were $(14,8),(10,5),(0,0)$. Restricting the middle search to the fixed set raised its depth to six. Figure~\ref{fig:tree} took two, four and five reads on 4,096, 4,032 and 4,032 inputs respectively, whereas the shortest certificates had lengths two, three and four on 11,776, 128 and 256 inputs.

Across the 32 subsets of $\{0,1/5,\ldots,1\}$ containing zero and six grid diameters, 63 combinations had zero cost, 66 had nonzero cost with transitive proximity and 63 violated transitivity. For the 24 admissible combinations of a triple in~\eqref{eq:triple} and a diameter, grouping the last row by transcript and representing each data pair by its maximum yielded 5,184 checks of the selector policy.

\paragraph{Evidence and search}
For~\eqref{eq:certificate}, we tested all 256 binary cubes and 28 pairs of positions, assigning the two grades from $\{0,1/3,2/3,1\}$ in all 16 ways, with zero elsewhere. For diameters $2\eps\in\{0,1/3,2/3,1\}$ all 458,752 lengths matched exhaustive search, while substituting the actual score for $u_N$ would give 552 errors. Separate enumeration checked 18,350,080 conditional ranges and 27,146 graph certificates, allowing probes outside the queried rows. The archive~\citep{Liu2026software} records the sampling rules and checksums for the six input files. Our computations used Python 3.12.12 with NumPy 2.3.5, SciPy 1.17.0 and scikit-learn 1.8.0, and the figure scripts use Matplotlib 3.10.8.

\section{Proofs for local bounds, selectors and certificates}\label{app:technical}
\subsection{Critical-set bounds on a single fiber}
\begin{proof}[Proof of Lemma~\ref{lem:triangular}]
Whenever several scores share a minimizing table, that input forces their entire critical union. Raising any unread critical entry to its cap gives the indistinguishable alternative of Theorem~\ref{thm:single}, even with known constants.

We proceed by induction on $d$, observing that the union is empty whenever $h=0$ or the tree stops immediately. If $\lambda$ is feasible it minimizes every score, giving at most $d\le F(d,h)$ positions for positive $d,h$. Otherwise every feasible table dominates some $\lambda^w$ obtained by raising just $\lambda_w$ to $\ell_B$ at a position with $c_w\ge\ell_B$. By monotonicity each score attains its minimum at some $\lambda^w$.

Let $x$ be the first probe and group the scores minimized by $\lambda^x$, taking the group to be empty if $c_x<\ell_B$. For a nonempty group the run on $\lambda^x$ has at most $d-1$ probes left for its critical positions other than $x$. Each remaining score has a minimizer $\lambda^w$ with $w\ne x$, so if any remain the reply $\lambda_x$ preserves their minima and all their critical positions away from $x$. The inspected term becomes a known constant on this branch.

Counting $x$ once and applying induction to the remaining scores gives at most
\[
 1+(d-1)+F(d-1,h-1)=F(d,h)
\]
positions for a nonempty group. For an empty group, since $F(d,h)-F(d-1,h)=\min(d,h)$, the bound is
\[
 1+F(d-1,h)\le F(d,h).
\]
\end{proof}

\begin{proof}[Proof of Lemma~\ref{lem:shared}]
Set entries in $S$ to zero and all others to their caps. Every $\lambda_x$ is binary, and $\lambda_x=1$ would imply $L_g\ge g_x$ for every mask, excluding $x$ from $S$. Since $W_B\setminus S$ supplies a unit witness, this table is feasible. Each score is at most $u_g$, yet raising any of its critical entries to one gives at least $v_g$. Equation~\eqref{eq:gap} and Corollary~\ref{cor:union} now force the entire union.
\end{proof}

\subsection{Constructions for graded and binary views}
\begin{proof}[Proof of Theorem~\ref{thm:graded}]
Put $\beta=1/2$ and use rows $i=0,\ldots,m$ with second-role values $b=0,1$. Each pair of distinct positive rows $i,j$ shares a column $c_{ij}=c_{ji}$ permitted only in these two rows. Add $h$ selector columns and $h$ groups of $m$ data columns, all permitted in every row including row 0. For both values of $b$, form the views by assigning one to selectors, $\beta$ to other permitted entries and zero elsewhere.

In row $i\ge1$ at $b=0$, denote the pair entry $f(i,0,c_{ij})$ by $x_{ij}$, selector $a$ by $s_{ia}$ and data entry $k$ in group $a$ by $z_{iak}$. Beyond their caps, these variables need satisfy only
\[
 \max(x_{ij},x_{ji})=\beta,\qquad \max_a s_{ia}=1 .
\]
Row 0 and the entries at $b=1$ can supply all other witnesses at their caps. Giving weight $\beta$ to the pair entries, selectors other than $a$ and data group $a$ in row $i$, and zero elsewhere, yields
\begin{equation}
 Q_{ia}=\min\left\{\beta,\max\left\{
 \max_{j\ne i}x_{ij},\max_{u\ne a}s_{iu},\max_k z_{iak}
 \right\}\right\}.
 \label{eq:selector}
\end{equation}
Each query can score zero by setting every argument in~\eqref{eq:selector} to zero while leaving all other entries at their caps, including $s_{ia}=1$. Since $h\ge2$, every permitted position in a queried row occurs in some mask, giving~\eqref{eq:kgrade} by Corollary~\ref{cor:union}.

Among two remaining rows $i,j$, a reply $x_{ij}=\beta$ settles row $i$, while a smaller value forces $x_{ji}=\beta$ and settles row $j$. After $m-1$ eliminations read the last row's pair entries and selectors. A unit selector settles all but at most its own query, so at most one data group remains, giving a total of at most $(m-1)+(m-1)+h+m$ probes.

As in Theorem~\ref{thm:common}, follow the cap table until the first visit to the last active row, after at least $m-1$ probes. In this row set all pair and data entries to zero and make the first selector tested the sole unit, choosing any selector if none is tested. This feasible completion gives score zero for the query indexed by that unit. Raising any argument of~\eqref{eq:selector} alone to its cap increases the score by $\beta>2\eps$, forcing $m-1$ pair entries, $h-1$ zero selectors and $m$ data entries. Since $h\ge2$, at least one zero selector must be read, which requires testing the unit first and proves~\eqref{eq:dgrade}.
\end{proof}

\begin{proof}[Proof of Theorem~\ref{thm:switch}]
Form the views of Theorem~\ref{thm:graded} with all permitted entries set to one. Each pair still needs a unit incidence, but any permitted position can now witness its row maximum. Keeping the background at its caps satisfies all remaining constraints.

Let $R_i$ consist of the $m-1$ pair positions $P_i$, the $h$ selectors and the $h$ groups $Z_{ia}$ of $m$ data positions each. Query $(i,a)$ gives weight $\gamma$ to $P_i\cup Z_{ia}$, zero to $s_{ia}$ and $\gamma/2$ elsewhere in $R_i$, vanishing off the row. The sole unit $s_{ia}=1$ gives score zero, while the cap table gives $\gamma$. Writing $s_{ia}$ also for its position, we obtain from~\eqref{eq:T}
\[
 T_{ia}(\eps)=
 \begin{cases}
 R_i\setminus\{s_{ia}\},& 2\eps<\gamma/2,\\
 P_i\cup Z_{ia},&\gamma/2\le 2\eps<\gamma,\\
 \varnothing,&2\eps\ge\gamma .
 \end{cases}
\]
Taking the union over $a$ includes every selector in the first case since $h\ge2$, and only pair and data positions in the second. This gives the fixed costs, with the constant $\gamma/2$ sufficient in the third case.

\emph{Upper bounds.} Probing the pair entry of two unsettled rows gives every query in the inspected row score $\gamma$ on a unit reply and forces a unit in the other row otherwise. After $m-1$ such eliminations a full scan of the last row uses at most $m-1+h+mh$ additional probes, proving the first bound.

In the middle case read the remaining pair entries and test selectors until finding a unit or leaving just one untested. Let $a$ index the unit or, failing that, the untested selector. Every other query scores in $[\gamma/2,\gamma]$ because it either counts the known unit or excludes a selector already known to be below one. Reading group $a$ now reveals every term of weight $\gamma$ for query $a$. If their largest contribution is $v$, the score lies in $[v,\max\{v,\gamma/2\}]$. Both intervals admit a midpoint estimate within tolerance, at a total cost of at most
\[
 (m-1)+(m-1)+(h-1)+m=3m+h-3 .
\]

\emph{Lower bounds.} For $2\eps<\gamma$ the cap input forces at least $m-1$ probes before the last queried row is visited, as in Theorem~\ref{thm:common}. Keep all other rows at their caps and answer zero on every pair and data entry in this last row.

If $2\eps<\gamma/2$, let the first selector tested be the sole unit, choosing any one if none is tested. For its index $a$, query $a$ scores zero and raising any other permitted position to one increases the score by at least $\gamma/2$. Each must therefore be read, including a zero selector whose inspection entails a prior probe of the unit. This forces the whole row.

If $\gamma/2\le2\eps<\gamma$, answer zero on the first $h-1$ distinct selector probes and one on the last if tested. At termination let $r\ge1$ count the possible locations of a sole unit selector, so at least $h-r$ selectors have been tested. At each possible location $a$, query $a$ can score zero, yet raising an unread pair entry or an unread member of group $a$ would change its score to $\gamma$. Thus the last row alone requires at least
\[
 (m-1)+(h-r)+rm\ \ge\ (m-1)+(h-1)+m
\]
probes, to which we add the preceding $m-1$ probes.
\end{proof}

\subsection{Certificates on graphs}
\begin{proof}[Proof of Theorem~\ref{thm:graphcert}]
Reading the $k+d_i$ mandatory misses at each $i\in S$ certifies all neighbors by~\eqref{eq:incidence}, so one further high-grade hit per vertex outside $N[S]$ suffices.

By Proposition~\ref{prop:certificate}, each such vertex $v$ needs either a direct high-grade hit or an observed pair whose remaining witnesses all have high grade for $v$. The pair $(0,v)$ always retains its anchor. Every other pair containing a high-grade position at $v$ has exactly one alternative witness in the same two-by-two block, which must have been read as zero.

A zero anywhere in the block can force a high-grade hit in at most one queried row. Within its block, a zero at $b=0$ forces the other position at $b=0$, while a zero at $b=1$ forces the position at $b=0$ in its column. The other position forced in each case has $b=1$ and contributes to no query. Since the mandatory misses in $S$ can help only neighbors, each vertex outside $N[S]$ requires a distinct additional reply.

Let $T$ be a maximal independent set in the graph induced outside $N[S]$. Its closed neighborhoods cover the remaining vertices, so $k\ge1$ gives
\[
 q-|N[S]|\le\sum_{i\in T}(1+d_i)\le\sum_{i\in T}(k+d_i).
\]
Since $S\cup T$ is independent,~\eqref{eq:graphB} gives $C(f)\le B$, with equality on a table forcing $B$ misses. Corollary~\ref{cor:stars} gives the two search costs.
\end{proof}

\end{document}